\documentclass[twocolumn]{aastex631}
\usepackage{amsmath}
\usepackage[T1]{fontenc}
\usepackage{wasysym}  

\usepackage{longtable}
\usepackage{subfigure}
\usepackage{url}
\usepackage{threeparttable}
\usepackage{chemformula}
\usepackage{txfonts}
\usepackage{CJK}
\usepackage{bm}

\begin{document}
\begin{CJK}{UTF8}{gbsn}
% \linenumbers

\title{Tidal Disruption of a Gas Giant Planet by a White Dwarf }

\author[0009-0007-9545-2550]{Duo-Le Cao（曹多乐）}
\thanks{caodle@mail2.sysu.edu.cn} 
\affiliation{Department of Astronomy, School of Physics and Astronomy, Sun Yat-Sen University, Zhuhai, 519082, P. R. China}
\affiliation{CSST Science Center for the Guangdong-Hongkong-Macau Greater Bay Area, Sun Yat-Sen University, Zhuhai, 519082, P. R. China}
\author[0000-0001-5012-2362]{Rong-Feng Shen（申荣锋）}
\thanks{shenrf3@mail.sysu.edu.cn}
\affiliation{Department of Astronomy, School of Physics and Astronomy, Sun Yat-Sen University, Zhuhai, 519082, P. R. China}
\affiliation{CSST Science Center for the Guangdong-Hongkong-Macau Greater Bay Area, Sun Yat-Sen University, Zhuhai, 519082, P. R. China}
% \correspondingauthor{Rong-Feng Shen}

\begin{abstract}
Observational evidences suggest that Jupiter-like gas giant planets can exist near white dwarfs (WDs). If a gas giant planet approaches a WD sufficiently closely, it will undergo tidal disruption. In this work, we study the circularization, accretion and observational consequence of such an event. The circularization of the fallback debris stream is very inefficient due to weak general relativity effects. We propose that the potential energy dissipation mechanisms during the circularization stage include the nozzle shock, the stream-broadened collision, and the stream-disk interaction which we argue is the primary driver of energy dissipation at this stage. The strong stream-disk interaction rapidly increases the disk mass, driving the accretion rate to above the Eddington limit. Super-Eddington accretion drives an optically thick wind with the photospheric radius of $\sim 10^{12-13}\ \mathrm{cm}$ and temperature of $\simeq 10^{4}\ \mathrm{K}$. The resulting emission is primarily in the UV/optical bands, with a duration of $\sim 10-100~\rm  days$, and may be detected by the Ultraviolet Transient Astronomy Satellite and the Zwicky Transient Facility for sources within the Local Group. Observing along the optically-thin polar funnel of the quasi-spherical wind may expose the inner disk, enabling the X-ray emission with a luminosity of  $\sim 10^{39-40}\ \rm erg\ s^{-1}$ and a duration of a few to tens of days, detectable by the Wide-field X-ray Telescope of Einstein Probe. We crudely estimate that such WD-planet disruption event occurs at a rate of $ \sim \ 10^{-5}-10^{-4} ~\mathrm{ yr^{-1}\ Mpc^{-3}}$.

\end{abstract}

\section{Introduction} \label{sec: intro}
White dwarfs (WDs) are the compact remnants of dying low-mass stars. The minimum mass of WDs now observed is $0.17\, M_\odot$ \citep{2007ApJ...660.1451K}  and the maximum mass is $1.35\, M_\odot$  \citep{2021Natur.595...39C}. Its mass function has a peak at $0.6\, M_\odot$, which belongs to the carbon-oxygen WDs  whose cores are composed of carbon and oxygen \citep{2007MNRAS.375.1315K}. WDs represent the end states of the majority of stars and thus provide a unique laboratory for studying the fate of planetary systems after stellar evolution.

Generally no planet is expected in the vicinity of WDs. During their late stage of stellar evolution, low-mass stars expand outward to become red giants which can engulf nearby planets. However, several giant planetary companions associated with WDs have now been identified. A summary of these systems is presented in Table \ref{tab:WD+GGP}. In addition, several candidate WD planetary systems have also been proposed, such as NN Serpentis \citep{2010A&A...521L..60B}, DP Leonis \citep{2011Beuermann}, and RR Caeli \citep{2023MNRAS.523.5086R}. Furthermore, photometric and spectroscopic observations have revealed several WD systems hosting minor planets (asteroids, comets, moons, and interior fragments of larger planets), including WD 1145+017 \citep{2015Natur.526..546V}, SDSS J1228+1040 \citep{2019Sci...364...66M}, ZTF J0139+5245 \citep{2020ApJ...897..171V}, as well as SDSS J0107+2107, ZTF J0328-1219, ZTF J0347-1802, ZTF J0923+4236, and SBSS 1232+536  \citep{2021ApJ...912..125G}.  

Independent evidence for planetary material around WDs comes from the prominent metal lines observed in the spectra of some WDs, indicating atmospheric metal pollution \citep{2003ApJ...596..477Z,2014A&A...566A..34K}. Theoretically, during the evolution of WDs, heavy elements are expected to sink into the stellar interior under strong gravity, while lighter elements float to the surface \citep{1986ApJS...61..197P}, implying that WD surfaces should be devoid of heavy elements. Therefore, these pollutions are most likely caused by recently disrupted asteroids \citep{2003ApJ...584L..91J,2007ApJ...671..872Z}, comets \citep{2017ApJ...836L...7X} or, planets \citep{2019Natur.576...61G}, providing indirect evidence for the presence of planetary bodies around WDs.

The sources listed in Table \ref{tab:WD+GGP} were identified using various detection techniques, including, but not limited to, transit photometry, radial velocity measurements, and pulsar timing. However, these methods face their own challenges. For the transit photometry, the transit duration may be as short as a few minutes \citep{2020Natur.585..363V}, requiring high observing cadence \citep{2024MNRAS.533.1756R} . For the radial velocity method, WDs exhibit spectra dominated by hydrogen lines \citep{1992stas.book...77K,2009A&A...505..441K}, with very few metal lines; their spectral features are extremely broadened \citep{1992stas.book...77K} and often asymmetric \citep{1987ApJ...313..750G}, making it difficult to measure the Doppler shifts. For pulsar timing, the system must host a pulsar or a stable pulsating WD, making this method applicable only to a limited fraction of systems.

Here we consider a possible tidal disruption event (TDE) of a GGP by a WD. By constructing a theoretical model of the dynamical and radiative processes involved in this event, we predict its potential observational signatures. These predicted observational signatures may provide a basis for searching for WD-GGP TDEs in observational surveys. In particular, identifying a population of sources exhibiting observational features similar to those predicted by our model could provide indirect evidence for the possible past existence of GGPs in the vicinity of WDs. Therefore, our work may offer a potential observational approach to probing the possible existence of close-in GGPs around WDs.
 
In broad terms, TDE is a transient astronomical source produced when an object passes sufficiently close to a compact object and is torn apart by its tidal forces. Current TDE studies have primarily focused on disruption of stars by supermassive black holes (SMBHs), with some attention given to disruption of WDs by Intermediate-Mass Black Holes (IMBHs). TDEs of rocky planets and asteroids by compact objects have also been investigated  \citep{2003ApJ...584L..91J,2011ApJ...741...36B,2012MNRAS.423..505M,2014MNRAS.445.2244V,2020MNRAS.493..698M}. For example, \cite{2014MNRAS.444...93D} proposed that the tidal disruption of a terrestrial-icy planet by a WD could account for the transient IGR J17361-4441, while \cite{2022ApJ...928...94K,2023MNRAS.522.4265K,2024A&A...686A..87K} invoked TDEs of rocky planets by neutron stars to explain repeating fast radio bursts and repeating X-ray bursts, and \cite{2019ApJ...881...75K} investigated planetary disruption events by stellar-mass black holes and estimated their occurrence rates in globular clusters.

Tidal disruption of GGPs has also been explored in several astrophysical contexts. Several studies have investigated the tidal disruption of GGPs by main-sequence stars \citep{2011ApJ...732...74G,2012MNRAS.425.2778M,2013ApJ...762...37L,2026A&A...707A.222M}, while the disruption of GGPs by pulsars or strange stars has also been considered \citep{2024EPJC...84..210N}. In the context of WDs, several studies have investigated the dynamical evolution and tidal disruption of GGPs in WD planetary systems, including \cite{2017ApJ...844L..16S,2020ApJ...889...45S,2021ApJ...922....4S} , \cite{2021MNRAS.501..507O,2023ApJ...950..128O,2025ApJ...978L..26O}, and \cite{2020ApJ...904L...3M}. These studies have established that dynamical interactions in post-main-sequence planetary systems can drive giant planets onto highly eccentric orbits and ultimately lead to tidal disruption by the WD. In this paper, we instead investigate the tidal disruption of a GGP by a WD and focus on the resulting fallback, accretion, and electromagnetic emission.

Any future observational detection of such a WD-GGP TDE and identification of its physical types would be considered as a breakthrough in the time-domain astronomy. Current wide-field time-domain surveys, such as the Zwicky Transient Facility (ZTF) \citep{2019PASP..131a8002B} and the Vera C. Rubin Observatory (VRO) \citep{2009arXiv0912.0201L}, have dramatically increased the discovery rate of transient sources. ZTF can generate on the order of $\sim 10^6$ alerts per night, while the VRO is expected to reach $\sim 10^7$ alerts per night\footnote{\url{https://rubinobservatory.org/}}. Among these transient sources, there may exist a population of novel or yet poorly understood events. The WD-GGP TDE may be one of plausible physical origins for some of these transient.

In this paper, we study the debris gas dynamics after the tidal disruption of a GGP by a WD, and predict the observational property of the flare. In  $\S$ \ref{sec: formation of the TDE}, we discuss the possible scenarios of forming WD-GGP systems where GGPs are disrupted. In $\S$ \ref{sec: Disruption}, we describe the dynamical characteristics of WD-GGP TDEs and compare the fallback mass rates and energy release rates for different types of disrupted planets. In  $\S$ \ref{sec: Circularization}, we discuss several physical mechanisms for energy dissipation of the debris stream during the circularization stage. We calculate the evolution of disk accretion rate in the super-Eddington regime in $\S$ \ref{sec: Accretion}, and present the multi-wavelength light curves in $\S$ \ref{sec:Emission}. We further estimate the event rate of TDEs of free-floating planets by WDs and investigate whether the accreted material can trigger a nova outburst from the WD in $\S$ \ref{sec: Discussion}. We summarize the results in $\S$ \ref{sec: conclusion}.

\begin{table}

    \centering
    \caption{Known giant planet systems associated with WDs.}
    \renewcommand{\arraystretch}{1.0}
    \begin{tabular}{clc}
    \hline 

    \hline
    System name&  Host star 
&Planet mass ($M_{\jupiter}$)\\
    \hline
    WD 0806-661$^{a}$&  WD 
&$\sim 7$\\
    WD J0914+1914$^{b}$&  WD 
&ice giant\\
    WD 1856+534$^{c}$&  WD 
&2-14\\
    MOA-2010-BLG-477L$^{d}$&  WD 
&$1.43\pm 0.3$\\
    PSR B1620-26$^{e}$&  WD+pulsar 
&$\sim 2.5 \pm 1$\\
    TOI-1259$^{f}$&  K-dwarf 
&0.44\\
 QZ Serpentis$^{g}$&  WD+K4 star
&0.63\\
    $\nu$ Octantis$^{h}$&  Red subgiant &$2.19\pm0.11$\\
    \hline 

    \hline
    \end{tabular}
    
    \vspace{0.3cm}
    \tablecomments{
$a$ \cite{2011ApJ...730L...9L};
$b$ \cite{2019Natur.576...61G};
$c$ \cite{2020Natur.585..363V,2021Alonso_WD1856};
$d$ \cite{2021Natur.598..272B};
$e$ \cite{1993ApJ...412L..33T,2003Sci...301..193S};
$f$ \cite{2021MNRAS.507.4132M};
$g$ \cite{2022MNRAS.514.4629C};
$h$ \cite{2025Natur.641..866C}.
}
    
    \label{tab:WD+GGP}
\end{table}

\section{Formation of the TDE} \label{sec: formation of the TDE}
Generally, it is hard for a GGP to appear very close to the WD. First, the GGP must survive from the last evolution stage of the parent star. Whether a planet, after being engulfed by the expanded stellar envelope, is destroyed or remains largely intact depends on factors such as the planet's mass, orbital period, and the stellar mass \citep{2010MNRAS.408..631N,2013MNRAS.432..500N,2023ApJ...954..176Y}. If the planet has a large mass and orbits at a relatively large distance from the star, it is possible for it to survive even if it enters the stellar envelope. This increases the likelihood of GGPs existing near a WD. 

Next, we consider three possible channels to form a close-in WD-GGP system. The first possibility is that the orbits of the GGPs migrate inward. During the late stage of stellar evolution, the reduction of the gravity due to the stellar mass loss causes the planet's orbit to migrate outward while the star-planet tidal interaction causes the orbit to migrate inward. For terrestrial planets, the tidal interactions are weak, so they generally migrate outward. For GGPs, tidal interaction are very strong, and the evolution is driven by the combined effects of the above two. Therefore, the possibility of inward migration is sensitive to the initial orbital separation and eccentricity of the GGP \citep{2007AAS...211.6801J,2007ApJ...661.1192V,2009ApJ...705L..81V,2011ApJ...737...66K,2012ApJ...761..121M,2014ApJ...794....3V}. 

Secondly, a strong dynamical encounter between a WD and a star-GGP system may lead to two possible outcomes. In an exchange interaction, the WD replaces the host star, forming a close-in WD-GGP binary \citep{2019ApJ...885....2K}. Alternatively, the WD may capture a GGP from another system during a strong interaction, also forming a close-in WD-GGP system \citep{2022ApJ...928...94K}. Thirdly, via planet-planet scattering or other effects \citep{2018ApJ...852...85H,2019ApJ...885....2K,2022ApJ...928...94K} a free-floating GGP can be captured by the WD, forming a close-in WD-GGP system.

Then for a close-in WD-GGP system, it is necessary for the GGP to have a sufficiently high orbital eccentricity so that its pericenter distance is less than or equal to the tidal disruption radius, allowing the GGP to be disrupted by the WD.  The high orbital eccentricity of the GGP may arise from planet-planet scattering \citep{1996Sci...274..954R,2008ApJ...686..621F}, the Koza-Lidov mechanism in a triple system  \citep{1962AJ.....67..591K,LIDOV1962719,2016ARA&A..54..441N}, or secular chaos in a multi-planet system \citep{2011ApJ...735..109W}. 

It is worth noting that the Kozai-Lidov mechanism and secular chaos are long-term dynamical processes, through which the pericenter distance of the GGP may gradually decrease toward the tidal disruption radius. During this process, the planet could undergo partial TDEs before reaching the full disruption regime. Therefore, the full TDEs considered in this paper, involving GGPs on nearly parabolic orbits ($e\simeq 1$) are more likely to originate from short-term dynamical processes, such as strong scattering, exchange interactions, and capture events. 

For a given WD-GGP system, an individual partial TDE is expected to be less luminous than a full TDE due to the smaller fallback mass, and may remain undetected at a given distance. However, with continued orbital evolution, the GGP may eventually undergo complete disruption. Although the available mass at this stage could be reduced by previous partial disruptions, the final disruption may still produce observational signatures comparable to those of a full TDE if the cumulative mass loss is modest. Therefore, we cannot completely exclude the possibility that long-term dynamical processes, such as the Kozai-Lidov mechanism and secular chaos, could also produce full TDE-like observational signatures, to which the outcome of our theoretical prediction in this work would still be relevant.

\section{Disruption} \label{sec: Disruption}
In this paper, we consider the tidal disruption of GGPs that approach WDs on nearly parabolic orbits. A TDE occurs when a GGP's pericenter radius $R_{\rm p}$ reaches the tidal radius $\bm{R_{\rm t}} = R_{\rm pl}(M_{\rm wd}/M_{\rm pl})^{1/3}$ 
\citep{1988Natur.333..523R,1989IAUS..136..543P}.
Here  $M_{\rm wd} = m_{\rm wd}M_{\odot}$ is the WD mass, where $M_{\odot}$ is the solar mass, $M_{\rm pl} = m_{\rm pl}M_{ \jupiter}$ and $R_{\rm pl} = r_{\rm pl}R_{\rm \jupiter}$ are the mass and radius of the GGP, in units of the Jupiter mass $M_{\jupiter}$ and radius $R_{\rm \jupiter}$, respectively. The penetration factor is defined as $\beta 
 = \bm{R_{\rm t}}/R_{\rm p}$.  The pericenter radius is: 
\begin{equation}
    R_{\rm p}\simeq 1 \ \beta^{-1} m_{\rm wd}^{1/3}  m_{\rm pl}^{-1/3} r_{\rm pl} \,    R_{\odot}
\end{equation}
where $R_{\odot}$ denotes the solar radius. In this paper, we consider only the case of complete disruption ($\beta = 1$). The radius of a WD is given by the mass-radius relationship \citep{1972ApJ...175..417N,1983ApJ...267..315P,2010MNRAS.409L..25Z}:
\begin{equation}
\label{Eq:R_wd}
    R_{\rm wd} = 1.3\times 10^{-2}\ \left[1 - \left( \frac{m_{\rm wd}}{1.44}
  \right)^{4/3}\right]^{1/2} m_{\rm wd}^{-1/3}\, R_{\rm \odot}.
\end{equation}

When a GGP is tidally disrupted by a WD, the debris stream is thrown in a fan-like fashion into high eccentricity orbits with a large range of periods. Furthermore, about half the debris stream is bound to the WD and the other half is unbound \citep{1988Natur.333..523R}. In the frozen-in model \citep{2009MNRAS.392..332L}, the specific energy of the most bound debris $\Delta \epsilon  \simeq -GM_{\rm wd}R_{\rm pl}/R_{\rm t}^2$
gives an orbital period of 
\begin{equation}
\label{Eq:t_fb}
    t_{\rm fb} = \frac{\pi GM_{\rm wd}}{2^{1/2}\lvert \Delta \epsilon  \lvert^{3/2}}
    \simeq 1.4\ m_{\rm wd}^{1/2} m_{\rm pl}^{-1}r_{\rm pl}^{3/2}\ \rm days,
\end{equation}
which would be the characteristic timescale of the debris mass fallback. The orbital semi-major axis $a_{\rm 0}$ of the most bound debris is $   a_{\rm 0} \sim R_{\rm t}^2/(2R_{\rm pl})\simeq 5.2\ m_{\rm wd}^{2/3}m_{\rm pl}^{-2/3}r_{\rm pl}\, R_{\odot}$. 

%Hereafter we consider the case $\beta = 1$ only. 

Next, we use the following simple analytic function to describe the debris mass fallback rate:
\begin{equation}
\label{eq:M_fb}
    \dot{M}_{\rm fb}(t) = \frac{\Delta M}{t_{\rm fb}}\left( \frac{t}{t_{\rm fb}} \right)^{-5/3} {\rm exp}\left( - \frac{5t_{\rm fb}}{3t}   \right),
\end{equation}
where $\Delta M\sim M_{\rm pl}/2$ is the total debris mass bound to the WD. This particular form of function is chosen such that it can mimic very closely the results found in hydrodynamic simulations of tidal disruption of polytropic stars, e.g., in \cite{2013ApJ...767...25G}. Moreover, it guaranties that $\int_{\rm 0}^{\infty} \dot{M}_{\rm fb}dt = \Delta M$.

Note that Eq. \eqref{eq:M_fb} is adopted from hydrodynamic simulations of stellar TDEs by SMBHs, which differ from WD-GGP disruptions, particularly in the internal structure of the disrupted objects, as GGPs may contain a dense core. Thus, Eq. \eqref{eq:M_fb} provides an approximate description of the fallback rate for WD-GGP TDEs without a dense core. However, in this work, we focus on the order of magnitude of the peak fallback rate. Since the core accounts for only a small fraction of the total planetary mass, we expect that its inclusion to has only a minor impact on the resulting fallback rate curve. Furthermore, as shown by the calculations in Sections \ref{sec: Circularization} - \ref{sec:Emission}, our main results and predicted observational signatures are not strongly sensitive to the detailed shape of $\dot{M}_{\rm fb}(t)$.

\begin{figure}[ht!]
\centering
     \includegraphics[width=3.5in]{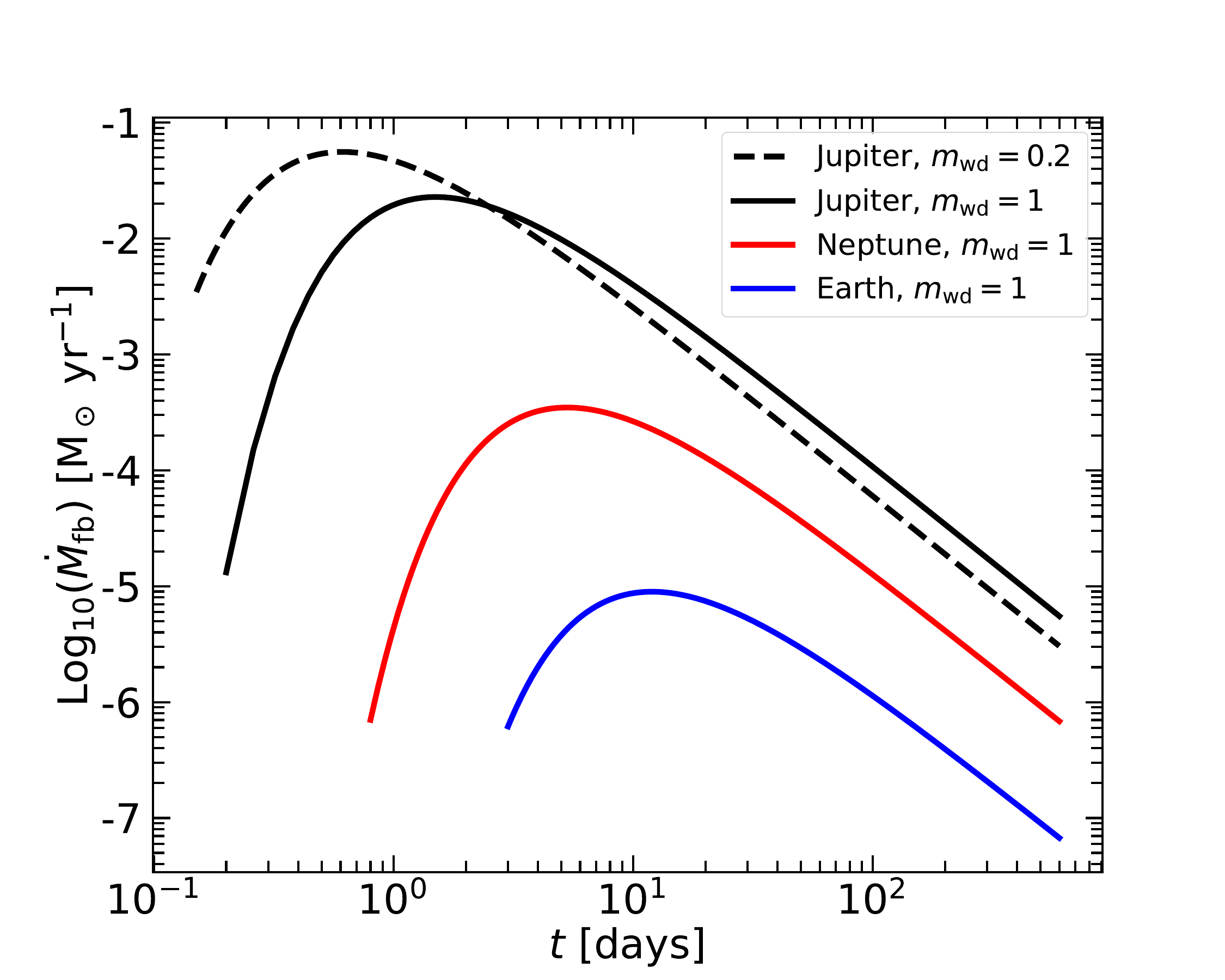}
   \includegraphics[width=3.5in]{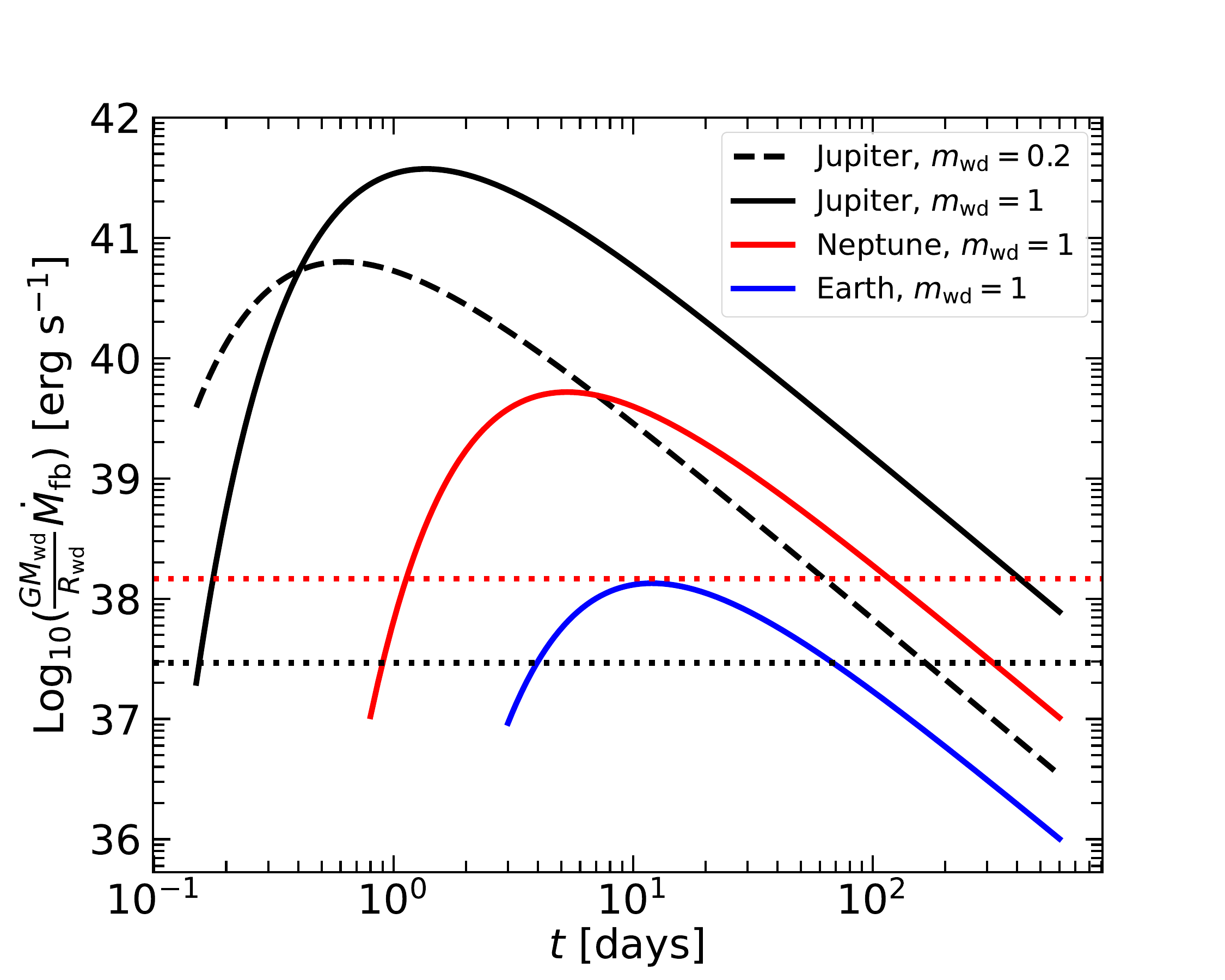}

\caption{The debris fallback mass rate history (top) of a WD-planet TDE and its energy release rate history (bottom) via accretion to the WD. The black, red, and blue lines represent Jupiter, Neptune, and Earth, respectively. The solid and dashed lines correspond to WD masses of $m_{\rm wd}=1$ and $0.2$, respectively. In the bottom panel, the red dotted line and the black dotted line represent the Eddington luminosities for $m_{\rm wd} = 1$ and $0.2$, respectively, with the radiation efficiency factor set to $\eta \sim GM_{\rm wd}/(R_{\rm wd}c^2)$. 
\label{fig: Mfb}}
\end{figure}

Figure \ref{fig: Mfb} presents the fallback rate curve (top) and the energy release rate curve via accretion $GM_{\rm wd}\dot{M}_{\rm fb}/R_{\rm wd}$ (bottom), for different combinations of WD masses ($0.2$ and $1\,M_{\odot}$) and planets (Jupiter, Neptune and Earth).

For $m_{\rm wd}=1$, the fallback timescale $t_{\rm fb}$ increases progressively from Jupiter to Neptune and Earth, thus the peak fallback rate and the accretion energy release rate decrease monotonically. A more massive WD tends to have a smaller peak fallback rate (cf. Eq. \ref{Eq:t_fb}) but a higher energy release rate (cf. Eq. \ref{Eq:R_wd}), where we adopt a radiation efficiency of $\eta \sim GM_{\rm wd}/(R_{\rm wd}c^2)$. Figure \ref{fig: Mfb} (bottom) shows that for the disruption of Jupiter by a WD, the luminosity significantly exceeds the WD Eddington luminosity, $L_{\rm Edd} \sim 10^{38}\ \rm erg\ s^{-1}$, while for an Earth-mass planet the peak luminosity is roughly comparable to $L_{\rm Edd}$.

\subsection{Rocky planets vs GGPs}
Though not our focus in this work, for completeness here we briefly discuss some characteristics of WD-rocky planet TDEs. As already been shown in Figure \ref{fig: Mfb}, the peak energy release rate in the rocky planet disruption case ($\simeq 10^{38}~\rm erg\ s^{-1}$) is much lower than that in the GGP case ($\simeq 10^{41}~\rm erg\ s^{-1}$). This indicates that WD-GGP TDEs may produce substantially brighter emission than WD-rocky planet TDEs under otherwise comparable conditions, suggesting that individual WD-GGP TDEs could be more readily observable.

Moreover, the accretion disks formed in the two cases also differ substantially. Rocky planets/asteroids are composed primarily of solid materials. For the debris disk formed after their disruption, the outer regions of the disk are still made of solids, while material in the inner regions may be vaporized by irradiation from the WD, giving rise to a gaseous component \citep{2011ApJ...732L...3R}. In contrast, GGPs consist predominantly of hydrogen and helium gas. Consequently, their tidal disruptions would give rise to a gaseous fluid accretion disk.

Owing to the presence of dust in their outer regions, a rocky planet's post-disruption debris disk can give rise to detectable infrared excess emission \citep{2003ApJ...584L..91J,2005ApJ...632L.119B} through the dust-reprocessing of WD radiation. In contrast, gaseous fluid accretion disks are generally not expected to show a significant infrared excess, as they lack dust and instead radiate predominantly at shorter wavelengths depending on their temperature and accretion rate. 

These two types of disks also differ significantly in disk temperature and spectral wavelength. Rocky planets' debris disks typically have temperatures on the order of $\sim 10^3\ \rm K$ \citep{1987Natur.330..138Z,2003ApJ...584L..91J}, with their emission predominantly in the infrared band. In contrast, gaseous accretion disks can reach much higher temperatures, up to $\sim 10^{5-6}\ \rm K$ \citep{2014MNRAS.444...93D}, with radiation primarily emitted in the UV/optical, and even extending into the X-ray bands.

In this work, we focus exclusively on the GGP-WD TDEs.

\section{Circularization of Streams} \label{sec: Circularization}
\subsection{General consideration}
After the GGP is disrupted, its debris stream will undergo a circularization process. Here, we first estimate the total energy to be dissipated during this process, then we consider the possible mechanisms of energy dissipation. For simplicity, we assume that the debris stream forms a circle ring after circularization. Due to the angular momentum conservation, the ring has a radius of $R_{\rm c} = (1+e_{\rm 0})R_{\rm p}$ and a specific energy of 
\begin{equation}
\label{epsilon_c}
\epsilon_{\rm c} = -\frac{GM_{\rm wd}}{2(1+e_{\rm 0})R_{\rm p}},
\end{equation}
where $e_{\rm 0}\simeq 1 - 2R_{\rm pl}/R_{\rm t}\simeq 0.8$ denotes the eccentricity of the most bound debris stream orbit before circularization.

According to Eq. \eqref{epsilon_c}, the total dissipated energy in the circularization process is about: 
\begin{equation}
\label{Eq:Delta_E_c}
\Delta E_{\rm c} \simeq \Delta M( \Delta \epsilon - \epsilon_{\rm c})
    \simeq 2.7 \times 10^{44} \ m_{\rm wd}^{2/3}m_{\rm pl}^{4/3}r_{\rm pl}^{-1} \ \rm  erg.
\end{equation}
If we assume that the circularization timescale is $\sim(1- 10)\, t_{\rm fb}$, then the luminosity during this process is $\sim 10^{38-39}\ \rm erg\ s^{-1}$. As will be discussed in Section \ref{sec:Stream-disk interaction}, a fraction of this energy may be advected into a newly formed precursor disk, while the remaining portion may be radiated via thermal radiation.

\subsection{Dissipation mechanisms}
A WD-GGP TDE has some distinctions from a stellar TDE by a SMBH regarding the circularization process. For the latter, it was suggested that the debris stream would dissipate energy through the self-crossing collision caused by the general relativistic apsidal precession \citep{1988Natur.333..523R,2017MNRAS.464.2816B,2021SSRv..217...16B}. 

For a GGP disrupted by a WD, however, the apsidal precession effect is very weak, with a very small precession angle of \citep{2006gere.book.....H}: 
\begin{equation}
\label{Delta phi}
\Delta \phi = \frac{6\pi}{1+e_{\rm 0}}\frac{GM_{\rm wd}}{c^2R_{\rm t}}\sim 10^{-5}\ m_{\rm wd}^{2/3}m_{\rm pl}^{1/3}r_{\rm pl}^{-1}\ \rm rad.
\end{equation}
Therefore, the stream self-crossing collision might be weak and is insufficient in dissipation. Other effects might be considered.

\subsubsection{Nozzle shock}
\
The first to consider is the nozzle shock effect. As the debris stream approaches the pericenter, it is compressed in the vertical (z-axis) direction and a shock arises, dissipating an amount of kinetic energy of 
\citep{2009ApJ...697L..77R,2014ApJ...783...23G,2021SSRv..217...16B,2022MNRAS.511.2147B}
\begin{equation}
\label{Eq:E_no}
    \Delta E_{\rm no} = \Delta Mv_{{\rm z,s}}^2
     \simeq 1.7\times 10^{41}\ m_{\rm pl}^2r_{\rm pl}^{-1} \ \rm erg
\end{equation}
where $v_{{\rm z,s}}\sim 0.1 \sqrt{GM_{\rm pl}/R_{\rm pl}}$ is the maximum vertical velocity. It follows that $\Delta E_{\rm no}/\Delta E_{\rm c} \sim 10^{-3} $, with an energy dissipation rate of $\dot{E}_{\rm diss,no}\sim \Delta E_{\rm no}/t_{\rm fb}\simeq 1.4\times 10^{36} \ \rm erg\,s^{-1} $. This suggests that the nozzle shock is insufficient to circularize the stream as well.

\subsubsection{Stream-broadened collision and precursor disk}
\label{sec:Stream-broadened collision and precursor disk}
Next, we consider the possibility that the dissipation at the nozzle shock, though the amount of the dissipated energy is negligible, might cause the stream to expand sideways as it moves away from the pericenter. The broadened outgoing stream collides with the incoming stream near the apocenter. In effect, this is equivalent to an increased precession angle  $\Delta \phi$ \citep{2021SSRv..217...16B}.

As was illustrated in Figure \ref{fig:circulrization and accretion process}(a), the widths of the inward and outward debris streams are $w_{\rm 1}$ and $w_{\rm 2}$, respectively. The nozzle shock may significantly broaden $w_{\rm 2}$, resulting in $w_{\rm 2}>>w_{\rm 1}$, thus potentially triggers a stream-broadened collision at the apocenter.

The stream-broadened collision is expected to be relatively inefficient, producing only weak emission. During the collision, a portion of the debris stream gains energy and angular momentum, forming an outflow, while another fraction loses energy and angular momentum, and falls back toward the vicinity of the WD, to assemble into a precursor disk. 

However, because the stream-broadened collision is still weak, the amount of circularized material that supplies the precursor disk is likely limited. It is plausible that even after several $t_{\rm fb}$ the debris streams do not experience significant energy loss, thus the mass of any precursor disk formed in the vicinity of the WD only gradually increases. A similar scenario has been proposed by \citealt{2025arXiv251202147L}. In that work, the returning debris is produced through stream-stream collisions induced by general relativistic effects, whereas in our case here it is generated by stream-broadened collisions. Figure \ref{fig:circulrization and accretion process}(a) and (b) provide a simple schematic illustration. 

We notice that recent simulations indicate that the debris stream does not significantly widen near apocenter, i.e., $w_{\rm 1}\sim w_{\rm 2}$, after the nozzle shock \citep{2026ApJ...999L..40K,2026ApJ...996L..21H}. This would obviously delay or disfavor the formation of a precursor disk, but these simulations focus exclusively on the tidal disruption of main-sequence stars by SMBHs. From Eqs. \eqref{Eq:Delta_E_c} and \eqref{Eq:E_no}, one can estimate that $\Delta E_{\rm no}/\Delta E_{\rm c} \propto m_{\rm wd}^{-2/3}$, meaning that the dissipation efficiency of the nozzle shock actually increases when the central object mass drops. Therefore, even though the debris stream may not significantly widen after the nozzle shock in the SMBH case, this conclusion does not necessarily hold when the central object is a WD. In addition, simulations by \cite{2026OJAp....962785A} indicate that hydrogen recombination and molecular hydrogen formation in the debris stream might enhance energy dissipation at the nozzle shock, which may help the widening of the debris stream near apocenter. 

Here, we make a crude estimate of the energy dissipation rate due to stream-broadened collisions. We expect the energy dissipated by stream-broadened collisions to depend on the collision location and cross-sectional area. Collisions closer to the WD may dissipate more energy, while a larger cross section may involve more material. We assume $E_{\rm diss,sb}\propto (w_{\rm 2}/w_{\rm 1})^2$, giving $\dot{E}_{\rm diss,sb}\sim (w_{\rm 2}/w_{\rm 1})^2\Delta E_{\rm c}/t_{\rm c}$ (see Appendix  \ref{sec:Critical Mass of the Precursor Disk}), where $t_{\rm c}$ is the circularization timescale. Taking $w_{\rm 2}\sim 10\,w_{\rm 1}$ and $t_{\rm c}\sim 100\,t_{\rm fb}$, we obtain $\dot{E}_{\rm diss,sb}\sim 10^{35}\ \rm erg\, s^{-1}$.

Overall, under our assumption, it is possible for the width of the debris stream to significantly broaden near the apocenter after passing through the nozzle shock, and the stream-broadened collision could occur. Although the collision dissipates only very limited amount of energy, it may trigger the formation of the precursor disk and potentially lead to further energy dissipation.

Still, a major uncertainty of this scenario is whether the debris stream can indeed be significantly broadened after the nozzle shock, i.e., whether $w_{\rm 2}>>w_{\rm 1}$ can be achieved. If  $w_{\rm 2}\sim w_{\rm 1}$, the stream-broadened collision may be insufficient to form a precursor disk and trigger strong stream-disk interactions, in which case the overall circularization timescale could be substantially prolonged. We emphasize that the proposed circularization scenario is tentative and requires further hydrodynamic investigation, especially for the central object mass dependence of the nozzle shock efficiency. 

\subsubsection{Stream-disk interaction}
\label{sec:Stream-disk interaction}
\begin{figure}[ht!]
\centering
     \includegraphics[width=3.5in]{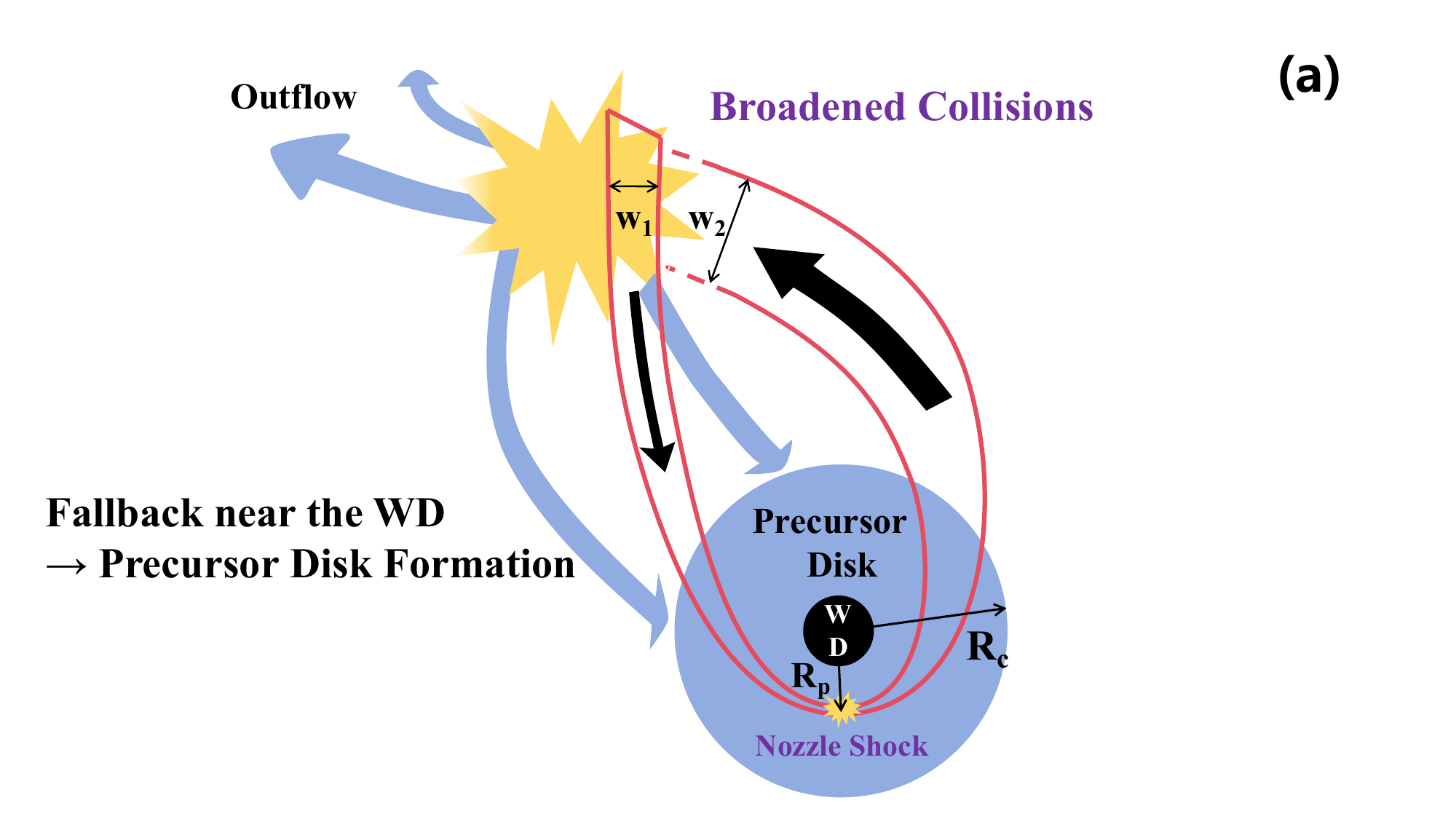}
   \includegraphics[width=3.5in]{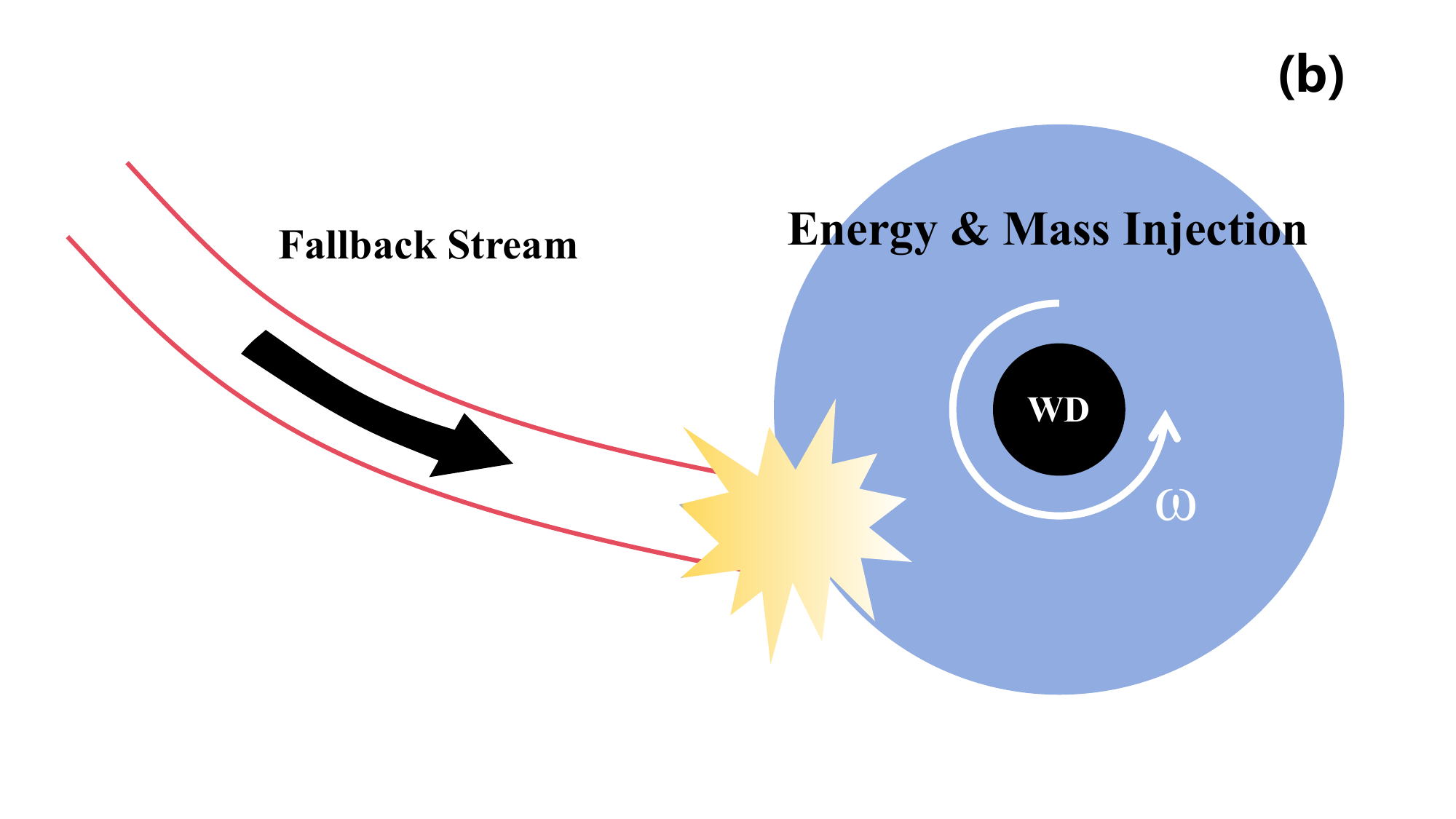}
      \includegraphics[width=3.5in]{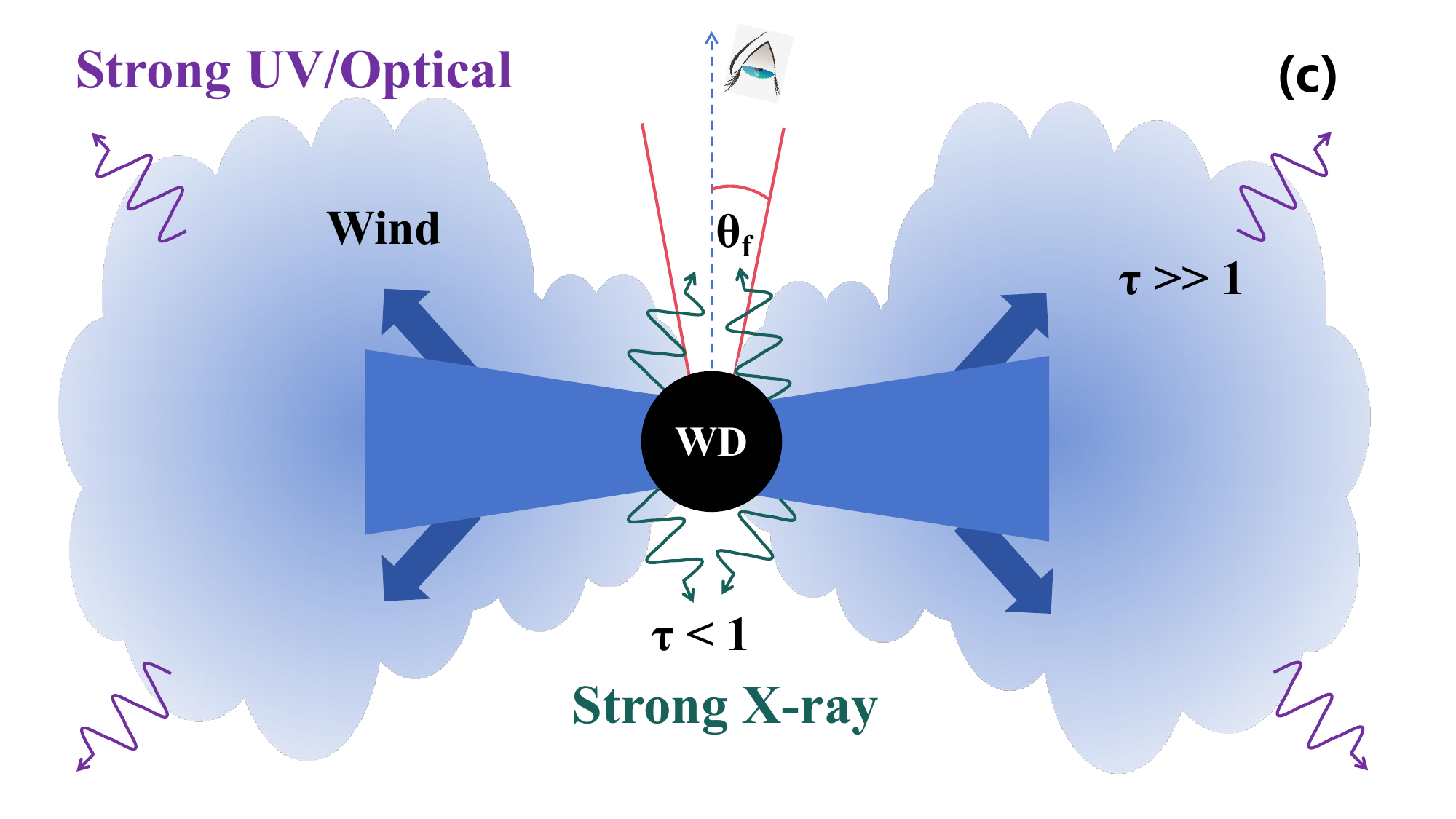}

\caption{Schematic illustration of the debris stream circularization and accretion onto the WD. \textbf{(a):} Due to the nozzle shock effect, the debris stream may collide (stream-broadened collisions) near the apocenter. Part of the material loses energy and falls back toward the WD, forming a precursor disk. \textbf{(b):} After several $t_{\rm fb}$, stream-broadened collisions gradually increase the mass of the precursor disk. Once the disk reaches a critical mass, strong stream-disk interactions may be triggered. 
 \textbf{(c):} Once the accretion rate exceeds the Eddington limit, the enormous radiation can drive a disk wind, and the radiation is likely dominated by the wind photosphere. The optical depth ($\tau$) along the funnel region of the quasi-spherically wind near the inner disk is relatively low, i.e., $\tau \lesssim 1$, allowing X-ray emission from the inner disk to escape along the funnel direction. The X-ray emission can be observed when the observer's line of sight lies within the funnel half-opening angle $\theta_{\rm f}$.
\label{fig:circulrization and accretion process}}
\end{figure}

After several $t_{\rm fb}$, the mass of the precursor disk $M_{\rm d}(t)$ may increase due to stream-broadened collisions, as interactions between the stream and the disk persist. Because $M_{\rm d}(t)$ is small, the stream does not experience significant energy dissipation. Once $M_{\rm d}(t)$ reaches a critical mass $M_{\rm si}$, its momentum flux may match that of the stream, possibly triggering strong stream-disk interactions \citep{2022MNRAS.510.1627A,2024Natur.625..463S,2025arXiv251202147L}. In Appendix \ref{sec:Critical Mass of the Precursor Disk}, we estimate $M_{\rm si}\sim 10^{-3}\,M_{\rm pl}$. In this case, the stream may dissipate a substantial amount of energy on a short timescale $\sim t_{\rm fb}$, leading to rapid circularization, with an energy dissipation rate of $\dot{E}_{\rm diss,sd}\sim  \Delta E_{\rm c}/t_{\rm fb}\simeq2.3 \times  10^{39} \ \rm erg\,s^{-1} $, and thus a rapid increase of $M_{\rm d}(t)$.  Figure~\ref{fig:circulrization and accretion process}(b) provides a schematic illustration of this process, which is inspired by Figure~2 of \citealt{2025arXiv251202147L}. We anticipate that the emission from the precursor disk remains weak before the triggering of strong stream-disk interactions. 

We expect that most of the time the circularization phase is dominated by prolonged stream-broadened collisions and the gradual growth of the precursor disk, during which the energy dissipation of the debris streams remains relatively low. In contrast, the period of strong stream-disk interactions is much shorter, i.e., on a timescale $\sim t_{\rm fb}$, during which the energy dissipation rate is significantly higher.  

In summary, Table \ref{tab:circulrization} summarizes the characteristic timescales and energy dissipation rates of the different stages of the circularization process. The circularization timescale is estimated to be $t_{\rm c}\sim 100\,t_{\rm fb}$ (see Appendix  \ref{sec:Critical Mass of the Precursor Disk}). The nozzle shock and stream-broadened collisions last for $\sim t_{\rm c}$ and have relatively low energy dissipation rates of $\sim 10^{35-36}\ \rm{erg\,s^{-1}}$, whereas the stream–disk interaction lasts for $\sim t_{\rm fb}$ and dissipates energy much more efficiently, at a rate of $\sim 10^{38-39}\ \rm{erg\,s^{-1}}$.

\begin{table}
    \centering
    \caption{Characteristic timescales and energy dissipation rate of the circularization processes. The circularization timescale is estimated to be $t_{\rm c}\sim 100\,t_{\rm fb}$ (see Appendix  \ref{sec:Critical Mass of the Precursor Disk}), while $\dot{E}_{\rm diss}$ denotes the energy dissipation rate associated with each process.}
    \renewcommand{\arraystretch}{1.5}
    \begin{tabular}{clc}
    \hline 

    \hline
     Process& $\dot{E}_{\rm  diss}\  \rm (erg\,s^{-1}$)&Timescale\\
    \hline
       Nozzle shock& $\sim 10^{36}$&$\sim100 \,t_{\rm fb}$\\
     Stream-broadened collision& $\sim 10^{35}$&$\sim 100\,t_{\rm fb}$\\
     Stream-disk interaction& $\sim 10^{38-39}$&$\sim 10^{0-1}\,t_{\rm fb}$\\
    \hline 

    \hline
    \end{tabular}
    
    \vspace{0.3cm}
    
    \label{tab:circulrization}
\end{table}

\section{Accretion} \label{sec: Accretion}
Strong stream-disk interaction may be triggered after a delay of  several hundred $t_{\rm fb}$ following the disruption of the GGP. At this time, almost all debris has already falled back and passed the pericenter at least once.  Thus, the early fallback history (Eq. \ref{eq:M_fb}) may no longer be relevant to the mass supply process at this stage. Therefore, during the phase of strong stream-disk interaction, we approximate the mass supply rate from the stream to the disk to be
\begin{equation}
\label{Eq:M_dot_sup}
    \dot{M}_{\rm sup}(t)\simeq \left\{
    \begin{array}{ll}
\Delta M/t_{\rm sup},
& 0\lesssim t \lesssim t_{\rm sup},\\
0,&  t \gtrsim t_{\rm sup},
    \end{array}
    \right.
\end{equation}
where $t_{\rm sup}$ is the duration of the strong stream-disk interaction phase. We later quantify $t_{\rm sup}$ in terms of $t_{\rm fb}$.

We define the onset of strong stream-disk interaction as the starting time of  the mass supply, and for computational convenience, set this moment to $t = 0$. This definition is physically motivated, as all the earlier processes---the disruption, nozzle shock, stream-broadened collisions, and slow formation of precursor disk---are expected to produce little or no observable radiation. We therefore anticipate that the radiation detectable by current facilities arises only after the onset of strong stream-disk interaction. The elapsed time from the tidal disruption of the GGP to the onset of strong stream-disk interaction is estimated in Appendix  \ref{sec:Critical Mass of the Precursor Disk} to be $\sim 10^2\,t_{\rm fb}$.

Considering global mass conservation and angular momentum conservation, the disk evolution is determined by the following two coupled equations \citep{2008MNRAS.388.1729K,2014ApJ...784...87S,2023MNRAS.524.6358K}
\begin{equation}
\label{Eq:conservation}
\left\{
\begin{aligned}
&\frac{dM_{\rm d}}{dt} = -\dot{M}_{\rm acc} + \dot{M}_{\rm sup},\\
&\frac{dJ_{\rm d}}{dt} = -F_{\rm w}j_{\rm d}\dot{M}_{\rm acc} + j_{\rm c}\dot{M}_{\rm sup},
\end{aligned}
\right.
\end{equation}
where $\dot{M}_{\rm acc}\equiv M_{\rm d}/t_{\rm \nu}$ is the mass inflow rate at the disk outer radius $R_{\rm d}$, $M_{\rm d}$ is the mass of the precursor disk, and $t_{\rm \nu}$ is the disk viscous timescale at $R_{\rm d}$. The specific angular momentum of the disk at $R_{\rm d}$ is $j_{\rm d}=\sqrt{GM_{\rm wd}R_{\rm d}}$ and $j_{\rm c}=\sqrt{GM_{\rm wd}R_{\rm c}}$ is the specific angular momentum of the supplied material. The total angular momentum of the disk is $J_{\rm d}=j_{\rm d}M_{\rm d}$. $F_{\rm w}$ is the average ratio of the wind's specific angular momentum to that of the disk.

We assume that the wind does not exert any net torque on the disk. The angular momentum losses arise solely from the specific angular momentum carried away by the wind itself. Accounting for wind driven losses, the mass inflow rate at radius $R$ can be expressed as $\dot{M}(R)\propto R^s$ and $0\le s\le 1$ \citep{1999MNRAS.303L...1B}. Then the parameter $F_{\rm w}$ can be expressed as $F_{\rm w} = 2s/(1+2s)$. Specifically, $s = 0$ ($F_{\rm w} = 0$) corresponds to the absence of disk winds, while $s = 1$ ($F_{\rm w} = 2/3$) represents very strong mass loss. In this work, $0\le F_{\rm w} \le 2/3$ as a free parameter \citep{2008MNRAS.388.1729K,2014ApJ...784...87S}. 

Eq. \eqref{Eq:conservation} can be converted to one that governs the time evolution of $R_{\rm d}$:
\begin{equation}
\label{Eq:dR_dt}
   \frac{1}{2R_{\rm d}} \frac{dR_{\rm d}}{dt} = \frac{1- F_{\rm w}}{t_{\rm \nu}} +  \left( \sqrt{\frac{R_{\rm c}}{R_{\rm d}}} -1  \right) \frac{\dot{M}_{\rm sup}}{M_{\rm d}}.
\end{equation}

\subsection{Viscous timescale} \label{sec: viscous timescale}
To estimate the viscous timescale of the accretion disk, we first specify the thermodynamic properties of the disk. The total pressure in the disk includes both gas pressure and radiation pressure, i.e., $P_{\rm tot} = P_{\rm gas}+P_{\rm rad} = \rho k_{\rm b} T_{\rm c}/(\mu m_{\rm p}) + aT_{\rm c}^4/3$. Here $T_{\rm c}$, $k_{\rm b}$, $\mu$, $m_{\rm p}$, and $a$ are the mid-plane temperature, Boltzmann constant, the mean particle weight, i.e., $\mu = 0.6$, proton mass, and radiation constant respectively. Moreover, the local density is $\rho \sim \Sigma/(2H)$, where $\Sigma$ is local surface density. The height-scale $H$ is calculated by the hydrostatic equilibrium $H = \left( P_{\rm tot}/\rho \right)^{1/2} \Omega^{-1}$, where $\Omega$ is local Keplerian angular speed. 

Furthermore, we adopt the $\alpha$-disk model \citep{1973A&A....24..337S} in which the kinetic viscosity can be written as 

\begin{equation}
\label{Eq:v}
    \nu = \frac{2\alpha P_{\rm tot}}{3\Omega \rho} \simeq \alpha Hc_{\rm s},
\end{equation}
where $\alpha $ $ (0<\alpha<1)$ is the viscosity parameter, which is assumed to be constant, the sound speed is $ c_{\rm s}=\sqrt{P_{\rm tot}/\rho}$, and the Keplerian speed is $v_{\rm K} = \Omega R$, where $R$ is the radius corresponding to the local angular speed $\Omega$. The viscous timescale at $R_{\rm d}$ is given by
\begin{equation}
\label{Eq:t_visc}
    t_{\rm \nu} = \frac{R^2_{\rm d}}{\nu} \simeq  \alpha^{-1}h^{-2}(GM_{\rm wd})^{-1/2} R_{\rm d}^{3/2}
\end{equation}
where $h\equiv H/R$ denotes the aspect ratio. In principle, $h$ should be determined by the thermal equilibrium equation of the disk. However, for simplicity, we assume $h$ to be constant throughout this work. Under the initial parameter $R_{\rm d} = R_{\rm c}$ and $M_{\rm d} = \Delta M$, the initial viscous timescale can be calculated as: 
\begin{equation}
\label{Eq:t_visc0}
    t_{\rm \nu 0} 
   \simeq 0.4\ h^{-2}\alpha_{\rm -1}^{-1} m_{\rm wd}^{-1/2}m_{\rm pl}^{1/2}\,  t_{\rm fb}
\end{equation}
where $X_{\rm n} \equiv X/10^n$. 

As shown in Figure \ref{fig: Mfb}, if the accretion rate is comparable to the fallback rate, the resulting energy release significantly exceeds the Eddington luminosity. We therefore expect the early accretion phase after circularization to be characterized by super-Eddington accretion. In this regime, the accretion flow is expected to take the form of a slim disk with an approximately constant aspect ratio $h\sim 0.1-1$ at all radii \citep{2013LRR....16....1A,2016MNRAS.456.3929S,2016A&A...587A..13L}, which would correspond to a viscous timescale of $t_{\rm \nu0} \simeq (0.4-40) \, t_{\rm fb}$. 

\subsection{Accretion rate evolution}
\label{subsec:Accretion Rate}
For given values of parameter set $(t_{\rm sup}/t_{\rm fb},h,F_{\rm w})$, by numerically solving Eqs. \eqref{Eq:conservation} and \eqref{Eq:t_visc}, we can obtain the time evolution of $R_{\rm d}(t)$, $t_{\rm \nu}(t)$, and $\dot{M}_{\rm acc}(t)$. The coupled differential equations are solved using the adaptive Runge-Kutta algorithm.

\begin{figure}[ht!]
\centering
     \includegraphics[width=3.5in]{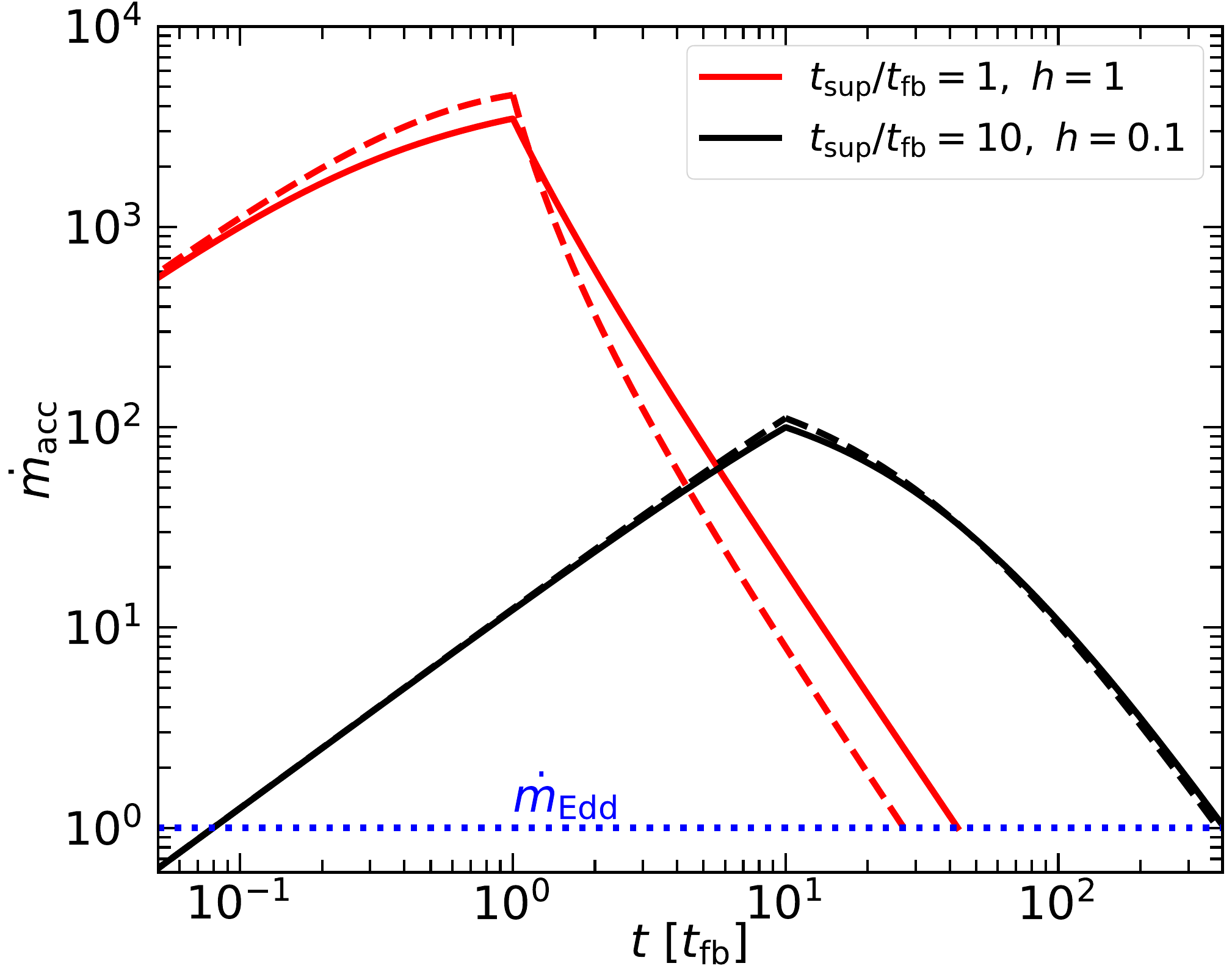}
   \includegraphics[width=3.5in]{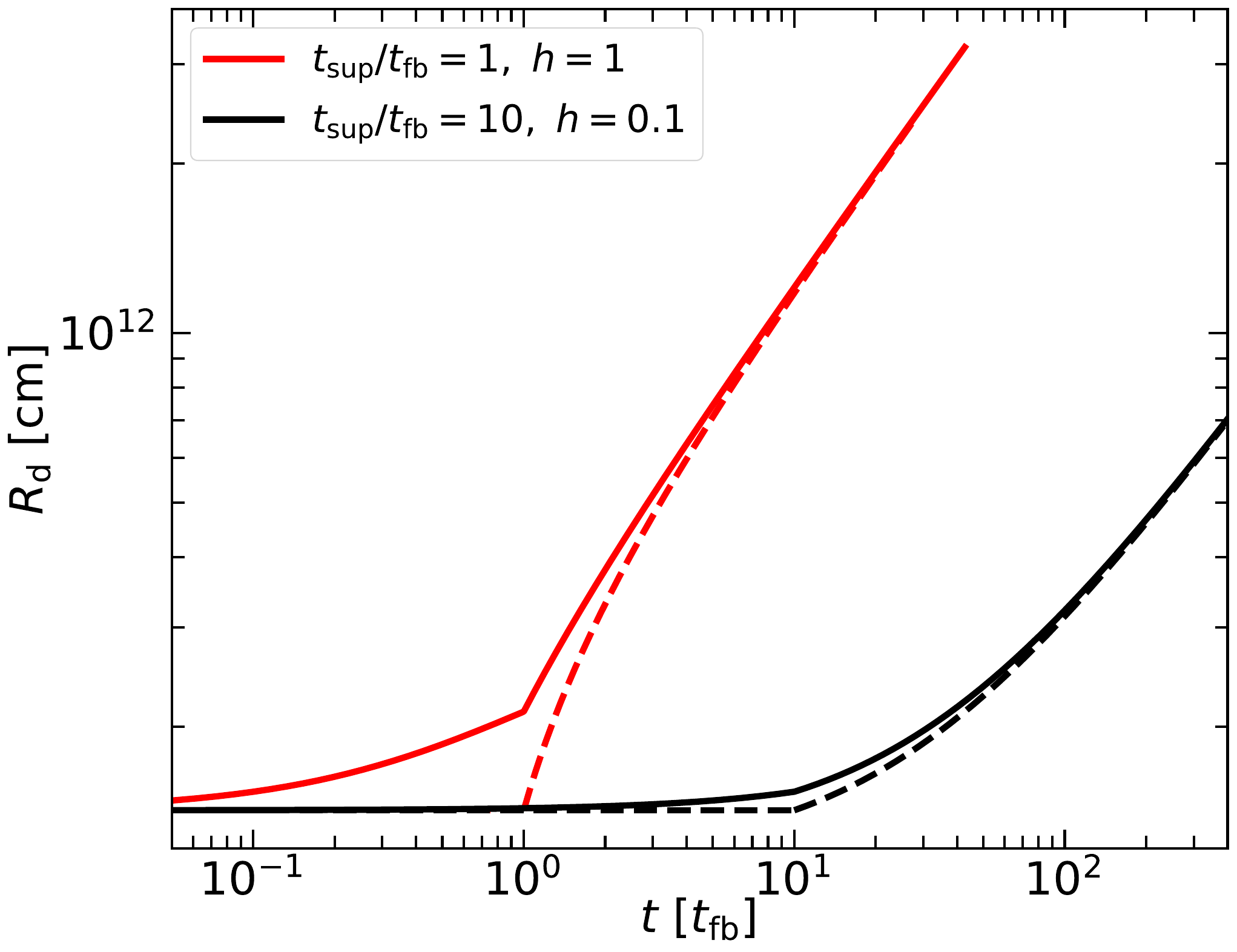}

\caption{The time evolution of the normalized disk accretion rate $\dot{M}_{\rm acc}(R_{\rm d})/\dot{M}_{\rm Edd}$ (top) and the disk radius $R_{\rm d}$ (bottom). In the two panels, the red and black solid lines represent the fast case and the slow case, respectively. The solid and dashed lines indicate the results of numerically solving Eq. \eqref{Eq:conservation} and analytical solutions (Eqs.\ref{Eq:M_dot_acc1}-\ref{Eq:M_dot_acc2}), respectively.
The default set of parameters is: $m_{\rm wd} = 1$, and $m_{\rm pl} =1$. In the top panel, the blue dotted line represents the Eddington accretion rate $\dot{M}_{\rm Edd} = L_{\rm Edd}/(\eta c^2)$ (for $\eta \sim 10^{-4}$). 
$F_{\rm w}$ has a very limited impact on the peak accretion rate and the duration of the super-Eddington phase, and is therefore set to $2/3$.
\label{fig:accretion parameters}}
\end{figure}

Note that, these three parameters may not be entirely mutually independent. Specifically, a shorter $t_{\rm sup}/t_{\rm fb}$ leads to a higher peak $M_{\rm d}$, which in turn results in a higher $\dot{M}_{\rm acc}$ and ultimately a larger $h$. A higher $\dot{M}_{\rm acc}$ also produces a stronger disk wind, corresponding to a larger $F_{\rm w}$. We find, however, that variation of $F_{\rm w}$ has a very limited impact, barely changing the peak accretion rate or the duration of the super-Eddington phase, so hereafter we fix $F_{\rm w} = 2/3$. Based on the above considerations, in the following we adopt the parameter set $(t_{\rm sup}/t_{\rm fb},h)=(10,0.1)$ as representing the slow case, and $(1,1)$ as representing the fast case. Figure \ref{fig:accretion parameters} shows the time evolution of $\dot{M}_{\rm acc}$ and $R_{\rm d}$. 

As shown in the top panel of Figure  \ref{fig:accretion parameters}, even in the slow circularization case ($t_{\rm sup}=10t_{\rm fb}$) with $h=0.1$, the peak accretion rate can reach $\dot{M}_{\rm acc}\sim100\dot{M}_{\rm Edd}$. At such highly super-Eddington accretion rates, a slim disk is expected to have an aspect ratio of $h\sim1$. Nevertheless, we adopt $h=0.1$ as a conservative assumption to account for uncertainties in the disk structure. This assumption provides conservative estimates for the UV/optical and X-ray light curves calculated in the following sections.

The top panel of Figure \ref{fig:accretion parameters} shows that, during the rising phase of the accretion rate, up to $t_{\rm sup}$, the system is dominated by strong stream-disk interactions, since the stream continuously supplies mass and angular momentum to the disk. In the declining phase, the disk evolves viscously in isolation, with winds removing part of its mass and angular momentum, while the remaining material is eventually accreted by the WD.  A larger $h$ leads to a shorter $t_{\rm \nu}$, higher peak accretion rate, more rapid disk evolution, and a shorter duration of the super-Eddington accretion phase. The parameter $t_{\rm sup}$ primarily affects the duration of mass supply and the magnitude of the peak accretion rate. A larger $t_{\rm sup}$ corresponds to a longer mass supply phase and a delayed peak time of the accretion rate. 

In the bottom panel of Figure \ref{fig:accretion parameters}, $R_{\rm d}$ increases monotonically with time. In the slow case, $R_{\rm d}$ remains nearly constant, varying by less than an order of magnitude, especially for $t\lesssim t_{\rm sup}$, whereas in the fast case, $R_{\rm d}$ increases much more substantially. This is because in the fast case $t_{\rm \nu}$ is much shorter (cf. Eq. \ref{Eq:t_visc0} ), so the viscous spreading of $R_{\rm d}$ is faster. At later times, both cases are dominated by the viscous evolution, so that $R_{\rm d}$ in creases as $\propto t^{2/3}$.  

As shown in the bottom panel of Figure \ref{fig:accretion parameters}, when $t \lesssim t_{\rm sup}$, the evolution of $R_{\rm d}$ is relatively slow, so it can be approximated as a constant, particularly in the slow case. Therefore, during this phase, the viscous timescale can be considered as being constant: $t_{\rm \nu} \simeq t_{\rm \nu0}$. Under this condition, by solving Eq. \eqref{Eq:conservation}, the analytical solution for the accretion rate $\dot{M}_{\rm acc}$ when $t \lesssim t_{\rm sup}$ is given by
\begin{equation}
\label{Eq:M_dot_acc1}
    \dot{M}_{\rm acc}(t) = \frac{\Delta M}{t_{\rm sup}}(1 - e^{-t/t_{\rm \nu0}}).
\end{equation}
The disk mass $M_{\rm d}(t)$ can be estimated as $M_{\rm d}(t) =  t_{\rm \nu0}\dot{M}_{\rm acc}(t)$, and the disk radius is constant $R_{\rm d}(t)\simeq R_{\rm c}$.

For  $t\gtrsim  t_{\rm sup}$, $R_{\rm d}$ can no longer be treated as a constant, and neither can $t_{\rm \nu}$. In this regime, Eqs. \eqref{Eq:dR_dt} and \eqref{Eq:t_visc}  can be solved analytically, yielding
\begin{equation}
\label{Eq:R_d}
    R_{\rm d}(t) \simeq R_{\rm c}\left(  1 + \frac{t - t_{\rm sup}}{t_{\rm \nu0}} \right)^{2/3},
\end{equation}
\begin{equation}
% \label{Eq:t_visc_change}
    t_{\rm \nu}(t) \simeq t_{\rm \nu0}\left(  1 + \frac{t - t_{\rm sup}}{t_{\rm \nu0}} \right).
\end{equation}
Similarly, Eqs. \eqref{Eq:conservation} and \eqref{Eq:t_visc} can be solved, for given $F_{\rm w}=2/3$, to yield
\begin{equation}
\label{Eq:M_dot_acc2}
    \dot{M}_{\rm acc}(t) \simeq \dot{M}_{\rm 0}\left(  1 + \frac{t - t_{\rm sup}}{t_{\rm \nu0}} \right)^{-2}
\end{equation}
where $\dot{M}_{\rm 0} \equiv \Delta M/t_{\rm sup}(1 - e^{-t_{\rm sup}/t_{\rm \nu0}})$ is the accretion rate at $t = t_{\rm sup}$ (cf. Eq. \ref{Eq:M_dot_acc1}). Note that for the case of no wind ($F_{\rm w}=0$), the solution to Eqs. \eqref{Eq:conservation} and \eqref{Eq:t_visc} would recover the canonical $\dot{M}_{\rm acc}\propto t^{-4/3}$ law (also see Eq. \ref{Eq:M_dot_acc_sub} below).

Figure \ref{fig:accretion parameters} also compares the results of the numerical (solid lines) and analytical (dashed lines) solutions for $\dot{M}_{\rm acc}(t)$ and $R_{\rm d}(t)$, which are broadly consistent.

\section{Emission}
\label{sec:Emission}
The strong stream-disk interaction envisaged in panel (b) of Figure  \ref{fig:circulrization and accretion process}  is pivotal in stream circularization. If the energy dissipated during the strong stream-disk interaction (as estimated in Eq. \ref{Eq:Delta_E_c}) is fully radiated away, the luminosity is $\sim 10^{38-39} \ \rm erg\ s^{-1} $, which may be observable. However, the disk accretion that immediately follows can reach a comparable luminosity within just  $\sim 0.1\,  t_{\rm fb}$, and the duration of the super-Eddington phase may be much longer than that of the strong stream-disk interaction. From an observational perspective, it is therefore difficult to distinguish the radiation component of the strong stream-disk interaction from that of the accretion. Additionally, the strong stream-disk interaction may deposit a fair fraction of the dissipated energy to the disk and drive an outflow. Therefore, we do not consider this radiation component separately in this work.

\subsection{Disk wind emission}
\label{sec:Disk Wind Emission}
As shown in the top panel of Figure \ref{fig:accretion parameters}, the accretion disk undergoes a super-Eddington accretion phase during the first several hundred days, with the peak accretion rate reaching $\sim 10^{2-3}\, \dot{M}_{\rm Edd}$. During this phase, the enormous radiation may drive a quasi-spherical disk wind, as illustrated in Figure \ref{fig:circulrization and accretion process}(c). By analogy with SMBH TDEs, strong outflows may regulate the luminosity during super-Eddington accretion, which may result in a logarithmic dependence of the luminosity on the accretion rate \citep{2016MNRAS.455.1211K,2017NatAs...1E..33L,2019Univ....5..131C}
\begin{equation}
    \label{Eq:L_wind}
    L (t)\simeq \left( 1 + \ln \dot{m}_{\rm acc} \right)  L_{\rm Edd}
\end{equation}
where $\dot{m}_{\rm acc} = \dot{M}_{\rm acc}/\dot{M}_{\rm Edd}$. The above expression is valid under the assumption $\dot{M}(R)\propto R$, which corresponds to the strong wind case $F_{\rm w} = 2/3$. However, the applicability of this prescription to WD accretion systems remains uncertain, given that it is extrapolated from SMBH TDEs. In a later sub-Eddington phase which we discuss in Section \ref{sec: sub-Eddington} , the disk wind would cease, and the radiation directly from the accretion disk dominates. 

The evolution of the wind photospheric radius is a complex process that depends on the wind properties and geometry. Physically, the wind photospheric radius is expected to increase with the bolometric luminosity. A higher accretion rate generally leads to a higher bolometric luminosity and drives a stronger disk wind, resulting in a higher wind density and, consequently, a larger photospheric radius. Therefore, a positive power-law dependence on the bolometric luminosity provides a phenomenologically reasonable description of this expected trend. Motivated by this consideration and following a similar treatment adopted in SMBH TDE studies, we employ a simple power-law prescription to describe the evolution of the wind photosphere.

Borrowing the photosphere treatment in the TDE module of the package Modular Open Source Fitter for Transients (\texttt{MOSFiT}) \citep{2019ApJ...872..151M} which describes the slowly evolving temperature in the UV/optical TDEs by SMBHs \citep{2019ApJ...873...92B,2020SSRv..216..124V} very well, we parameterize the photospheric radius of a quasi-spherical disk wind as
\begin{equation}
    \label{Eq:R_ph,opt}
    R_{\rm ph,opt}(t) = a_{\rm 0}\left[\frac{L(t)}{L_{\rm Edd}}\right]^l
\end{equation}
where $a_{\rm 0}$ is the semi-major axis of of the most bound material and $l>0$ is the power-law index. We note that this prescription is phenomenological, and its applicability to WD-GGP TDEs requires further investigation. The effective temperature of the photosphere is given by
$T_{\rm ph,opt}^4(t) =  L(t)/(4\pi\sigma R_{\rm ph,opt}^2) $ where $\sigma$ is is the Stefan-Boltzmann constant. The radiation from the photosphere is assumed to be in a blackbody spectrum. Since $T_{\rm ph,opt}\propto L^{1/4-l/2}$, thus $T_{\rm ph,opt}$ evolves in the same direction as $L$ for $l<1/2$, but in the opposite direction for $l>1/2$. Fitting the light curve data of 14 TDEs, \cite{2019ApJ...872..151M} show that most of the inferred values satisfy $l\gtrsim 1$. As shown by \cite{2020SSRv..216..124V}, for some TDE sources $T_{\rm ph,opt}$ evolves approximately in the same manner as $L$ near the peak. Therefore, below we consider $l=0.4$ and $1$ as two representative cases.

\begin{figure}[ht!]
\centering
   \includegraphics[width=3.5in]{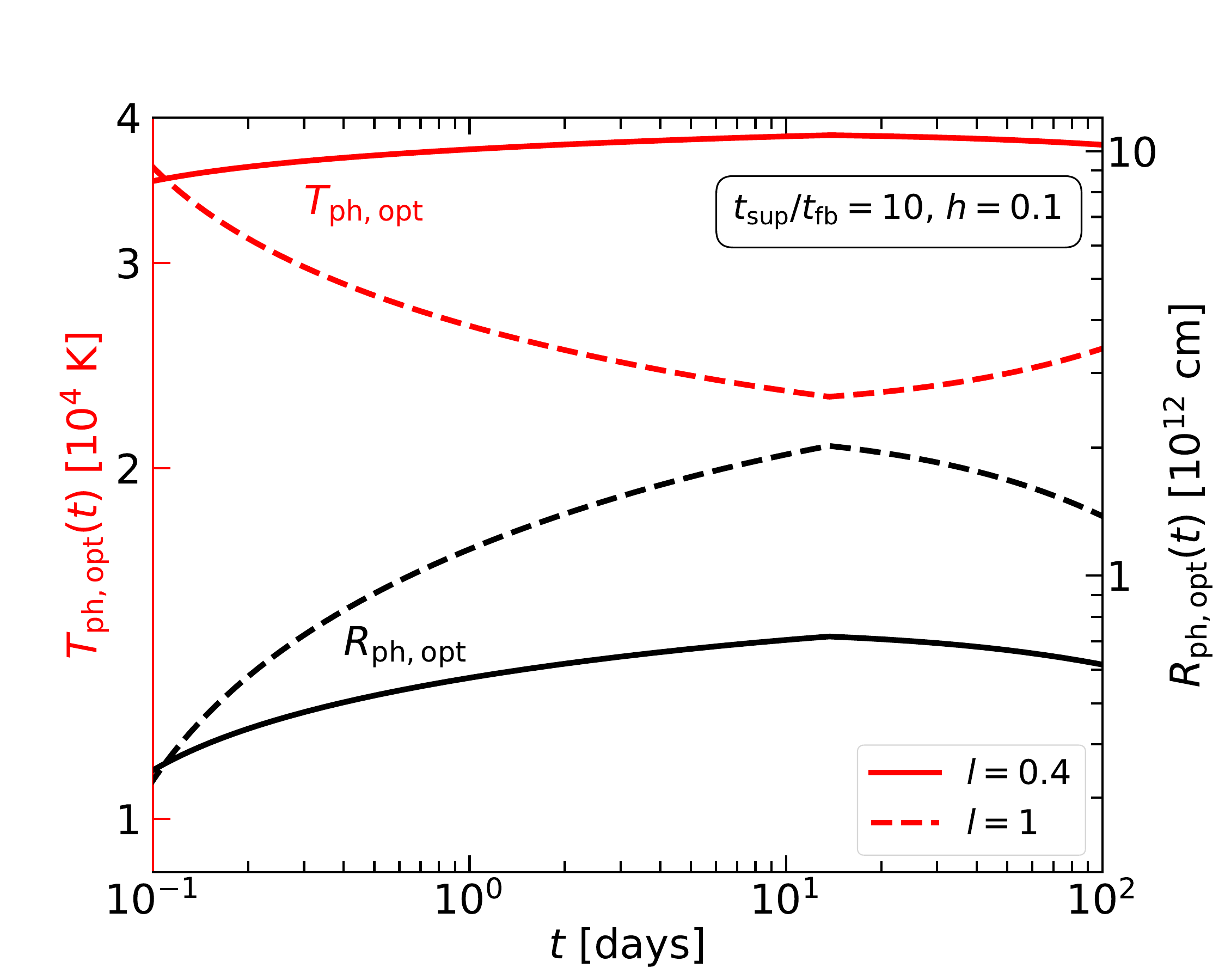}
     \includegraphics[width=3.5in]{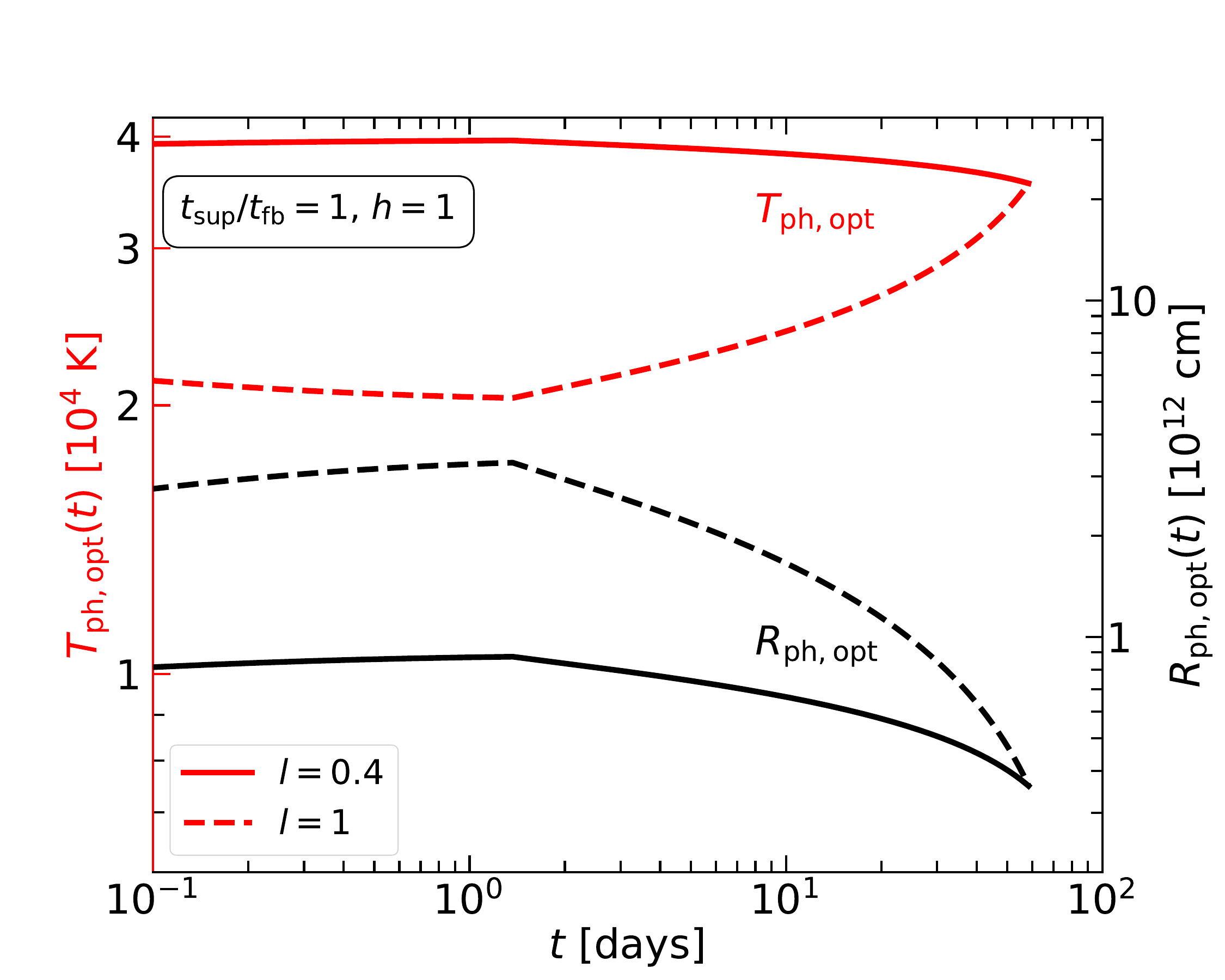}
     
\caption{The evolution of the photospheric temperature $T_{\rm ph,opt}$ and radius $R_{\rm ph,opt}$ for different values of $l$, as well as for the slow (top) and the fast (bottom) cases.
Solid and dashed lines correspond to $l = 0.4$ and $1$, respectively, while the red and black lines denote the evolution of the photospheric temperature $T_{\rm ph,opt}$, and radius $R_{\rm ph,opt}$, respectively. 
The default parameters are $m_{\rm wd} = 1$ and $m_{\rm pl} = 1$.
\label{fig: photosphere T_ph and R_ph}}
\end{figure}

Figure \ref{fig: photosphere T_ph and R_ph} shows the evolution of the photospheric temperature $T_{\rm ph,opt}$ and radius $R_{\rm ph,opt}$ for different values of $l$, as well as for the slow (top) and fast (bottom) cases. In two panels, the temperature remains approximately $T_{\rm ph,opt}\simeq 10^4 \ \rm K$ and the photospheric radius is $R_{\rm ph,opt}\sim 10^{12-13} \ \rm cm$.

The observed specific flux $F_{\rm \nu,obs}$ is calculated as $F_{\rm \nu,obs} =\pi B_{\rm \nu}(T_{\rm ph,opt}) R_{\rm ph,opt}^2/d_{\rm L}^2$ where $B_{\rm \nu}(T_{\rm ph,opt})$ denotes the Planck function and $d_{\rm L}$ is the luminosity distance. We consider the WD tidal disruptions of GGPs occurring within the Local Group, so the fiducial value is $d_{\rm L}\sim 1\ \rm Mpc$ \citep{2009MNRAS.393.1265K,2018A&A...609A..11K}.

\begin{figure}[ht!]
\centering
   \includegraphics[width=3.5in]{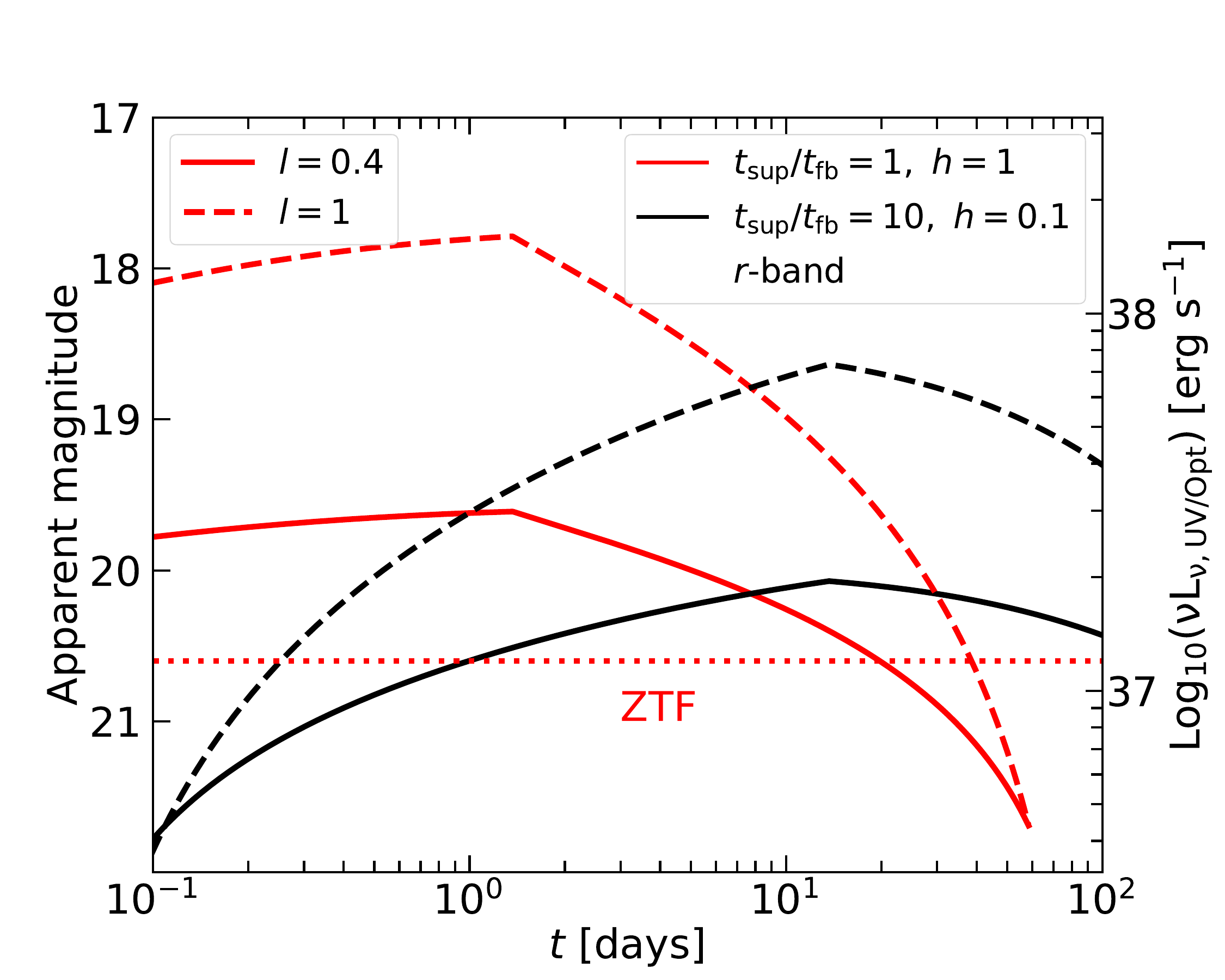}
     \includegraphics[width=3.5in]{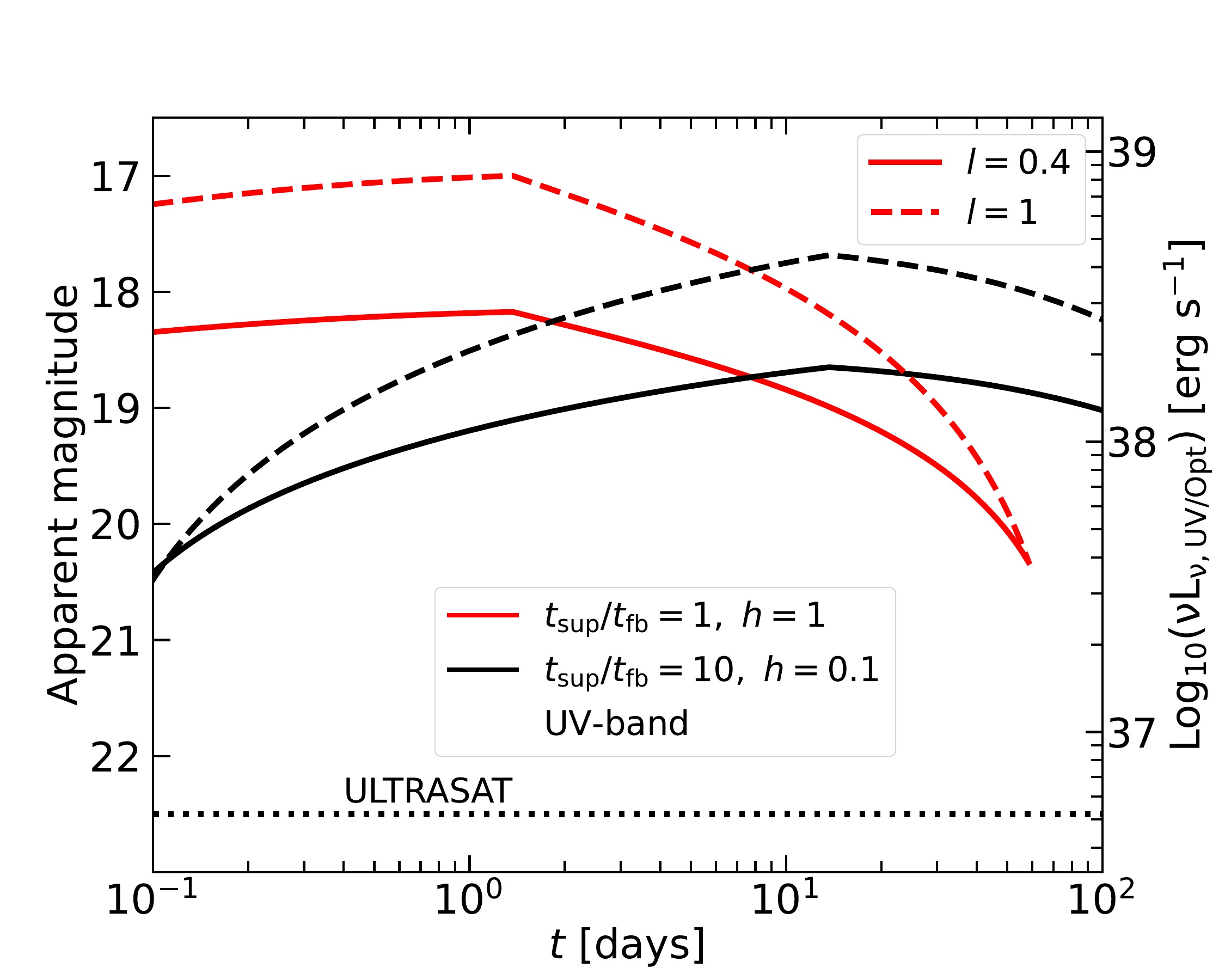}
     
\caption{UV/optical-band light curves and detector sensitivities. The luminosity distance of $d_{\rm L}=1~\rm Mpc$ is assumed. The top and bottom panels correspond to the $r$-band and UV-band ($\lambda= 250\ \rm nm$) light curves, respectively. The red and black lines represent the fast and slow cases, respectively. The solid and dashed lines correspond to $l=0.4$ and $1$, respectively. The red and black dotted lines represent the sensitivities of ZTF and ULTRASAT, respectively. The apparent magnitudes are given in the AB magnitude system. The default parameters are the same as those in Figure \ref{fig: photosphere T_ph and R_ph}. 
\label{fig:UV_optical light curve}}
\end{figure}

Figure \ref{fig:UV_optical light curve} shows the UV/optical light curves calculated from the above equations for both the fast and slow cases. The peak luminosity always occurring at $t \simeq t_{\rm sup}$. For $t \lesssim t_{\rm sup}$, the light curves rise, while for $t \gtrsim t_{\rm sup}$, they decline. For larger values of $l$, the observed peak luminosity is higher. Note that our calculation does not extend to the sub-Eddington accretion phase. When it stops at the point where $\dot{M}_{\rm acc}$ drops to $\dot{M}_{\rm Edd}$, according to Eq. \eqref{Eq:R_ph,opt} $R_{\rm ph,opt}$ would drop to $a_{\rm 0}$. This is why the lines for the two cases of $l$ values in Figures \ref{fig: photosphere T_ph and R_ph} and \ref{fig:UV_optical light curve} would converge at the ending point.

In Figure \ref{fig:UV_optical light curve} we also plot the observing sensitivities of  the Ultraviolet Transient Astronomy Satellite (ULTRASAT) \citep{2024ApJ...964...74S} and ZTF. For the former, which covers the wavelength range of $230-290~\rm nm$, we adopt $B = 22.5\ \rm mag$ in white light in $900\ \rm s$. The ZTF has a sensitivity of $r=20.6\ \rm mag$ for a $30\ \rm s$ exposure \citep{2019PASP..131a8002B}. It shows that the radiation in the UV-band can be detected throughout the entire super-Eddington accretion phase, whereas the detectability window of the $r$-band emission depends on specific model parameters, with emission around the peak being generally detectable.

\subsection{X-ray emission }
Hydrodynamic radiation simulations in the context of TDEs \citep{2018ApJ...859L..20D,2022ApJ...937L..28T,2025MNRAS.539.3473Q} show that during super-Eddington accretion, the accretion disk launches winds that are not perfectly spherically symmetric. The wind density is higher near the equatorial plane (the plane of the accretion disk) and lower near the polar regions (along the disk's rotation axis), with the low-density regions potentially forming an optically-thin ($\tau \lesssim1$) funnel (see Figure \ref{fig:circulrization and accretion process}c). Within the funnel region, the inner disk is exposed, potentially enabling the observation of strong, beamed X-ray emission \citep{2018ApJ...859L..20D,2025MNRAS.539.3473Q}.  For a funnel with half-opening angle $\theta_{\rm f}$, its solid angle is $\Delta \Omega \simeq \pi \theta_{\rm f}^2$, so the geometric beaming factor is $b \equiv 2\Delta \Omega/(4\pi) \simeq \theta^2_{\rm f}/2$, where the factor of 2 accounts for the two funnels in opposite directions.

Some simulations suggest that $\theta_{\rm f}$ depends on $\dot{m}_{\rm acc}$, with higher $\dot{m}_{\rm acc}$ corresponding to smaller $\theta_{\rm f}$ \citep{2009MNRAS.393L..41K,2018PASJ...70..108K,2022ApJ...937L..28T,2025MNRAS.539.3473Q}. For ultraluminous X-ray sources, it has been suggested that $\theta_{\rm f}\propto \dot{m}_{\rm acc}^{-1}$ \citep{2009MNRAS.393L..41K}. However, in the context of TDEs, this dependence has not been systematically quantified from simulations. By analogy with SMBH TDEs, we consider the possibility that the disk wind in WD-GGP TDEs is also quasi-spherical during the super-Eddington accretion phase, with an optically thin ($\tau \lesssim 1$) funnel forming in the polar regions. For simplicity, we assume that a well defined funnel forms only when $\dot{m}_{\rm acc} \gtrsim 10$, in which case $\theta_{\rm f}$ is taken to be $\theta_{\rm f} \sim 10^{\circ}-15^{\circ}$ and independent of the accretion rate \citep{2022ApJ...925..151T,2025MNRAS.539.3473Q}. Below this threshold, no prominent funnel structure is considered. 

Usually, X-ray emission from a WD accretion disk has two main contributions: one arises from the disk itself, and the other is produced as material from the disk inner edge lands onto the WD surface, releasing its remaining gravitational energy in a boundary layer \citep{1999AstL...25..269I,2014PhyU...57..377G}. However, during the super-Eddington accretion, due to the presence of a disk wind, most of the accretion disk's X-ray emission is obscured and absorbed. The X-ray emission from the boundary layer would be collimated (via Thompson scattering) by the disk wind into the funnel region, together with the X-ray emission from the polar surface of the WD. This emission is observable only to a polar observer whose line of sight lies within the funnel.

Assuming that the bolometric luminosity emerging from the funnel is comparable to that of the wind, i.e., $L(t)$ given by Eq. \eqref{Eq:L_wind} , the effective temperature can be estimated as $\sigma T^4_{\rm X} \sim L(t)/(4\pi  R_{\rm X}^2)$, where $R_{\rm X}\sim R_{\rm wd}$. Therefore it gives $T_{\rm X}\sim 10^6\ \rm K$. For a line of sight located within the funnel, the radiation is collimated and geometrically beamed and the apparent luminosity is therefore amplified by the beaming factor and is given by $L_{\rm X,app}(t) = L(t)/b$.  

Admittedly, the above theoretical picture is crude and speculative. Especially the existence of the boundary layer at such high accretion rates is questionable. However, the hard surface of the accretor would guarantee an inner extremely hot region. Future investigations is needed to clarify this picture in this regime of WD's super-Eddington accretion.

\begin{figure}[ht!]
\centerline{\includegraphics[width=3.5in]{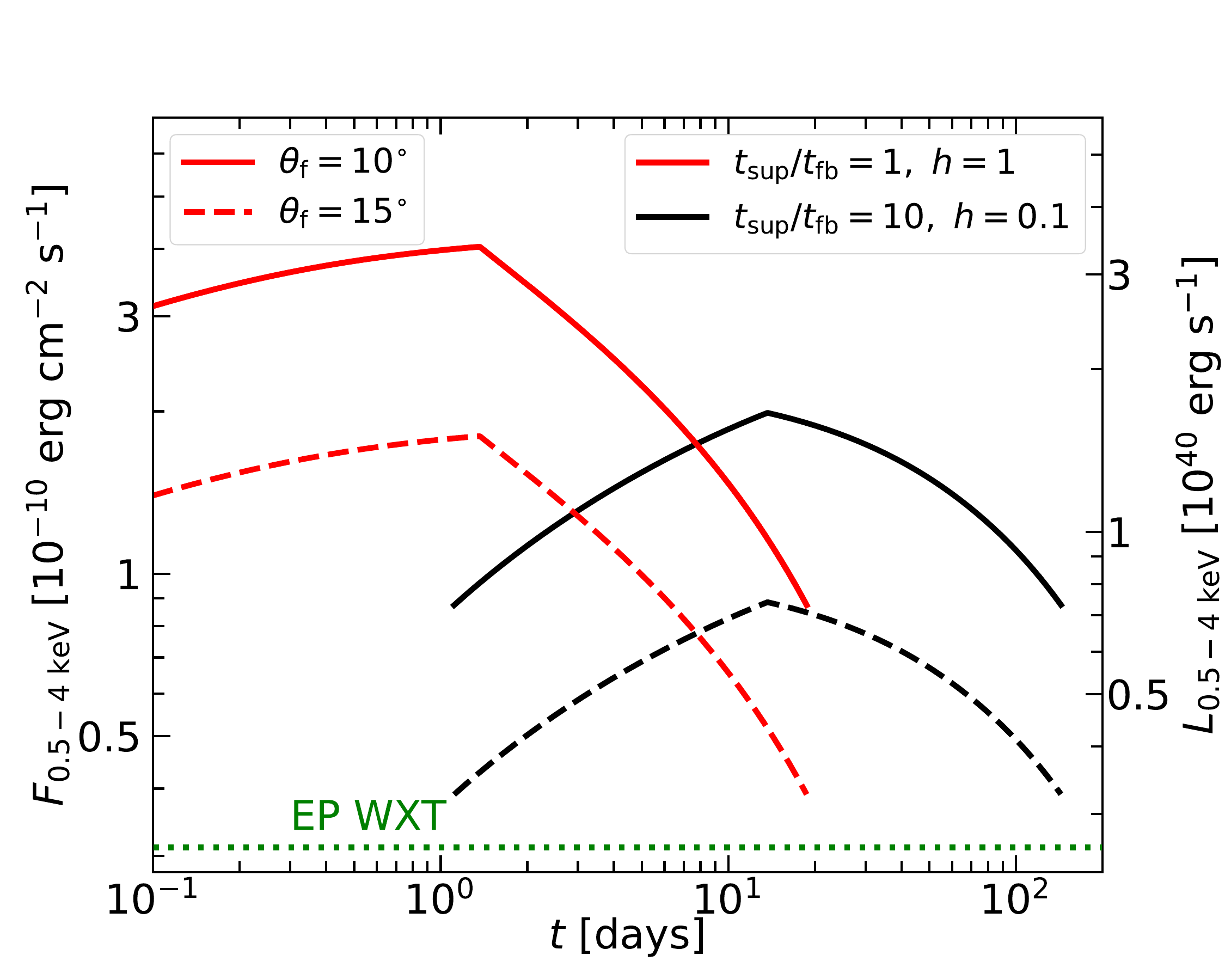}}
\caption{The evolution of the X-ray light curve in the $0.5-4\ \rm keV$ as seen by an observer within $\theta_{\rm f}$, for both fast and slow cases and various viewing angles. The solid and dashed represent $\theta_{\rm f} = 10^{\circ}$ and $15^{\circ}$, respectively. The red and black lines represent the fast and slow cases, respectively.
 The green dotted line represents the sensitivity curve of  EP WXT. The default parameters are also the same as those adopted in Figure \ref{fig: photosphere T_ph and R_ph}, with $d_{\rm L} = 1\ \rm Mpc$.
\label{fig: L_X}}
\end{figure}

Figure \ref{fig: L_X} shows the X-ray light curve in the $0.5-4~\rm keV$ as seen by an observer within $\theta_{\rm f}$, for both fast and slow cases and various viewing angles. At all times shown, the accretion rate of each curve satisfies $\dot{m}_{\rm acc} \gtrsim 10$. The peak of each curve occurs at $t \simeq t_{\rm sup}$, which corresponds to the end of the strong stream-disk interaction phase. The apparent luminosity in the soft X-ray band is $L_{\rm X,app}\sim 10^{39-40}\ \rm erg\ s^{-1}$. For $\dot{m}_{\rm acc} \lesssim 10$, the funnel region may not form, and the emitted X-rays could be roughly isotropic with a relatively low luminosity.

As Figure \ref{fig: L_X} shows, if the event occurs within a distance of $ d_{\rm L}=1\ \rm Mpc$, the X-ray emission from the funnel region during the super-Eddington phase could be detected by the Einstein Probe Wide-field X-ray Telescope (EP WXT), for which we adopt a sensitivity of $2.6\times10^{-11}\ \rm erg\ cm^{-2}\ s^{-1}$ in $ 10^3\ \rm s$ in the energy range of $0.5-4\ \rm keV$ \citep{2022hxga.book...86Y}.

\subsection{Sub-Eddington accretion}
\label{sec: sub-Eddington}
After the super-Eddington accretion phase ends, the disk wind ceases, and the disk becomes a standard thin disk. In this regime, the accretion rate evolution can be obtained by solving Eqs. \eqref{Eq:conservation} and \eqref{Eq:t_visc} and setting $F_{\rm w}=0$ and $\dot{M}_{\rm sup}=0$, which gives
\begin{equation}
    \label{Eq:M_dot_acc_sub}
    \dot{M}^{\rm sub}_{\rm acc}(t) = \frac{M_{\rm d}(t_{\rm Edd})}{t_{\rm \nu,thin}}\left[  1 + \frac{3(t - t_{\rm Edd})}{t_{\rm \nu,thin}} \right]^{-4/3},
\end{equation}
where $t_{\rm Edd}$, $M_{\rm d}(t_{\rm Edd})$, and $t_{\rm \nu,thin}$ denote the ending time of the super-Eddington phase, the disk mass there, and the viscous timescale at the onset of the sub-Eddington phase, respectively. For a standard thin disk, the aspect ratio is $h \sim 10^{-3}-10^{-2}$ \citep{1973A&A....24..337S,2002apa..book.....F}, thus the viscous timescale estimated from Eq. \eqref{Eq:t_visc} as $t_{\rm \nu}\propto h^{-2}R_{\rm d}(t_{\rm Edd})$ would be large: $t_{\rm \nu,thin}\simeq 4\times 10^3 \, t_{\rm fb}$, resulting a very low and slowly evolving accretion rate.

\begin{figure}[ht!]
\centerline{\includegraphics[width=3.5in]{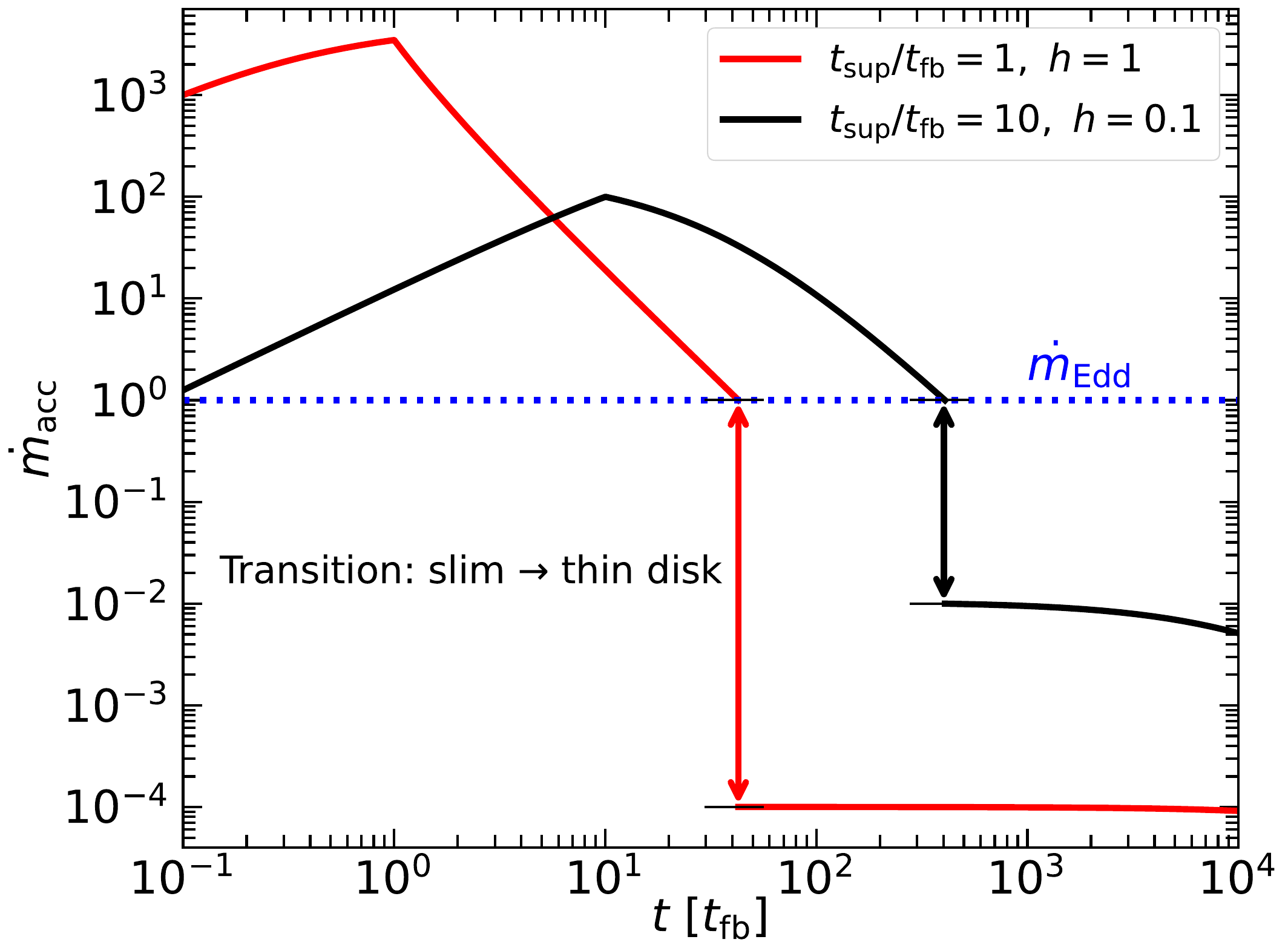}}
\caption{Accretion rate evolution in the super-Eddington and sub-Eddington regimes for the fast and slow cases. The red and black lines represent the fast and slow cases in the super-Eddington phase, while in the sub-Eddington phase both cases correspond to $h=0.01$. The blue dotted line denotes the Eddington accretion rate curve. In the super-Eddington accretion phase, the default parameters are the same as those adopted in Figure \ref{fig:accretion parameters}, the system transitions to the sub-Eddington accretion phase, in which $F_{\rm w} = 0$. 
\label{fig: M_dot_acc_sub}}
\end{figure}

Figure \ref{fig: M_dot_acc_sub} shows the evolution of the accretion rate in the super-Eddington and sub-Eddington regimes  for the fast and slow cases. The dramatic reduction of $h$ at the transition time $t_{\rm Edd}$ causes a sudden increase of $t_{\rm \nu}$, thus leading to the occurrence of the accretion rate drop-off  \citep{2014ApJ...784...87S,2022hxga.book....3L,2026ApJ...998..193G}. In principle, during the transition from the super-Eddington to the sub-Eddington regime, $h$ should gradually decrease and the disk wind should weaken accordingly. Meanwhile, if the viscous timescale is proportional to the total pressure, the disk may become subject to radiation-pressure instabilities, potentially leading to episodic outbursts \citep{2022hxga.book....3L,2026ApJ...998..193G}. For simplicity, we do not model the transitional phase in detail. Instead, we assume that $h$ takes two different constant values during the super-Eddington and sub-Eddington accretion phases, respectively, and neglect its transition between these two values. The bolometric luminosity in the sub-Eddington phase is $L_{\rm bol}\lesssim 10^{35} \ \rm erg\ s^{-1}$, much lower than that during the super-Eddington phase, and will not be discussed in detail here.  

\subsection{Radio emission}
During the accretion phase, the disk wind material may interact with the ambient medium, producing radio emission through synchrotron radiation of shock-accelerated electrons. Assuming that the wind velocity is comparable to the escape velocity at the circularization radius $R_{\rm c}$, we adopt $v_{\rm w}\sim (2GM_{\rm wd}/R_{\rm c})^{1/2}\sim10^{-3}c$. We adopt a strong disk wind case with $F_{\rm w}=2/3$, in which a substantial amount of material is carried away by the disk wind, with the total wind mass $M_{\rm w}\sim M_{\rm pl}/2$, yielding a kinetic energy of $E_{\rm k}\simeq M_{\rm w}v_{\rm w}^{2}/2\sim10^{44}\ \rm erg$. For a homogeneous ambient medium with $n_{\rm ISM}=1\rm\,cm^{-3}$, the deceleration timescale can be estimated as $t_{\rm dec}\simeq [3E_{\rm k}/(2 \pi n_{\rm ISM}m_{\rm p}v_{\rm w}^5)]^{1/3}\sim 10^2\ \rm yrs$ and the characteristic synchrotron frequency $\nu_{\rm m}$ is very low ($\sim 10^2~\rm Hz$) \citep{2013ApJ...778..107S}. Hence, the peak flux density \citep{2021MNRAS.507.4196M} at $\sim 1~\rm GHz$ is extremely low, $\sim 10~\rm nJy$ for $d_{\rm L}=1~\rm Mpc$, making it hardly detectable.

\section{Discussion}\label{sec: Discussion}
\subsection{Possibility of nova} \label{sec: Nova}
When a WD accrets enough mass, the hydrogen on the WD surface may undergo runaway nuclear fusion resulting in a nova explosion. Here, we estimate this possibility.

Firstly, we estimate the minimum mass required for a nova outburst on the surface of a WD. The accreted material may form a dense envelope on the WD surface. A nova outburst occurs when the pressure at the core-envelope interface $P_{\rm ce} = GM_{\rm wd}M_{\rm env}/(4\pi R^4_{\rm wd}f)$ reaches a critical value of order $10^{19-20} \ \rm dyn\ cm^{-2}$  \citep{1982ApJ...257..752F,1983ApJ...267..732M}, where $f$ denotes the fraction of the WD surface covered by the accreted material.  If the accreted material is uniformly distributed over the WD surface, i.e., $f =1$, using Eq. \eqref{Eq:R_wd}, one can derive a critical envelope mass required for a nova $M^{\rm c}_{\rm env} \simeq 0.05 \ \left[ P_{\rm ce}/(10^{19}\ \rm dyn/cm^2) \right] m_{\rm wd}^{-7/3}\  M_{\rm pl} f/1$, \citep{1981ApJ...243..926S,1982ApJ...257..752F}.    In reality, accreted material may concentrate near the WD equator. For weakly magnetized WDs, $f\sim 10^{-2}$ can be estimated from the aspect ratio $h$ during sub-Eddington accretion, whereas strongly magnetized WDs may have smaller $f$ due to accretion column formation \citep{2002apa..book.....F}. Consequently, a nova outburst may be triggered with an accumulated envelope mass as low as $M^{\rm c}_{\rm env} \simeq 5\times 10^{-4} \ \left[ P_{\rm ce}/(10^{19}\ \rm dyn/cm^2) \right] m_{\rm wd}^{-7/3} \ f/10^{-2}\  M_{\rm pl}$. 

The occurrence of a nova is also regulated by the accretion rate. If $\dot{M}_{\rm acc}$ is too high, the accreted material on the WD surface may undergo stable nuclear burning. The maximum accretion rate for producing a nova is $\sim 10^{-7}\, M_{\odot}\ \mathrm{ yr^{-1}}$, or $\sim 4\times10^{-3} \, \dot{m}_{\rm Edd}$ \citep{2013ApJ...777..136W}, which is comparable to the accretion rate at the early stage of the sub-Eddington phase (see Figure \ref{fig: M_dot_acc_sub}). Therefore, we assume that during the super-Eddington accretion phase, the material accreted onto the WD undergoes stable nuclear burning, while only the material accreted during the sub-Eddington phase can accumulate on the WD surface. 

Numerically solving Eqs. \eqref{Eq:conservation} and \eqref{Eq:dR_dt}, we obtain $M_{\rm d}(t_{\rm Edd})$, and this mass may ultimately accumulate on the WD surface and trigger a nova outburst. For $f = 1$, we find that cases with $h<0.1$ may potentially lead to nova when $F_{\rm w} = 2/3$. Furthermore, if $F_{\rm w}$decreases, a relatively large $h$ can also lead to a nova. Under the same conditions, a smaller $t_{\rm sup}$ is more likely to trigger a nova. For $f \sim 10^{-2}$, nova outbursts may occur throughout the parameter space explored in this work.

\subsection{Event rate} \label{sec: Event Rate}
In galaxies, the regions with the highest number density of WDs are generally located in the cores of GCs. Next, the event rate of a Jupiter-mass free-floating planets being disruptd by a WD in the cores of GCs will be estimated. For a GC, the total TDEs rate of planets by WDs can be calculated by \citep{2014MNRAS.444...93D,2019ApJ...885....2K,2021ApJ...911..104K}
\begin{equation}
\label{Gamma_TDE}
    \Gamma_{\rm TDE} = n_{\rm pl}(\pi {R_{\rm t}}^2)v_{\rm \infty} \left[ 
1+\frac{2G(M_{\rm pl}+M_{\rm wd})}{R_{\rm t} v_{\rm \infty}^2} \right]N_{\rm wd}
\end{equation}
where, $n_{\rm pl}$  and $N_{\rm wd}$ are the number density of planets and the number of WDs, respectively. $v_{\rm \infty} \simeq 10\ \rm km\ s^{-1}$ \citep{2013ApJ...769..107L,2019ApJ...885....2K} the relative velocity of the binary at infinity. The radius of the GC core is  $\simeq 1.5\ \rm pc$ \citep{1975AJ.....80..427P,2020rfma.book.....K}. The number density of WD is assumed to be a value of $\sim 10^4\ \rm pc^{-3}$ \citep{2009MNRAS.399L.156R}. Jupiter-mass free-floating planets have an abundance of 0.25 planets per main-sequence star \citep{2017Natur.548..183M}, corresponding to $n_{\rm pl}\sim10^{3-4}\,{\rm pc}^{-3}$ for GC core stellar densities of $\sim10^{4-5}\,{\rm pc}^{-3}$ \citep{2008MNRAS.386..553I,2020rfma.book.....K}.

Using Eq. \eqref{Gamma_TDE}, we estimate that in a typical GC, the tidal disruption rate of Jupiter-mas free-floating planets by WDs is $\Gamma_{\rm TDE} \sim 10^{-8}-10^{-7}\ \rm yr^{-1}\ cluster^{-1}$. There are currently about 160 observed GCs in the Milky Way. The total rate of TDE is $\Gamma_{\rm TDE,WM} \sim 10^{-6}-10^{-5}\ \rm yr^{-1}\ galaxy^{-1}$.  There are more than 1000 confirmed GCs in the Local Group \citep{2016IAUS..312..157G,2016IAUS..317..120L}, implying that the event rate could reach $\Gamma_{\rm TDE,LG} \sim 10^{-5}-10^{-4}\ \rm yr^{-1}\ Mpc^{-3}$ . This is a very rough estimate, since we do not account for tidal disruptions of planets by WDs occurring outside the cores of GCs.

\subsection{Comparison with other WD accretion transients} \label{sec: other}
The predicted emission from WD-GGP TDEs may resemble other WD accretion-powered transients. Here, we briefly compare them with companion-driven accretion systems, classical novae, and dwarf novae.

Stable WD accretion-powered systems, such as luminous supersoft X-ray sources, persist for $10^6-10^7$ yr \citep{1997ARA&A..35...69K}, much longer than the $\sim 10$ day timescale of WD-GGP TDEs. Dwarf novae typically exhibit outbursts lasting $2-20$ days, with luminosities of $\sim 10^{34}-10^{35}\ \rm erg\,s^{-1}$, dominated by UV/optical emission \citep{1995cvs..book.....W,2000MNRAS.317..343W,2001NewAR..45..449L}. Novae evolve over days to months and reach peak optical and soft X-ray luminosities of $\sim 10^{37}-10^{38}\ \rm erg\,s^{-1}$ \citep{2002MNRAS.333L..11O,2014AIPA....4d1002P,2021ARA&A..59..391C}. Although nova timescales and optical luminosities may overlap with those of WD-GGP TDEs, their soft X-ray luminosities are typically $2-3$ orders of magnitude lower.

\section{Conclusion} \label{sec: conclusion}
In this paper, we considered a scenario that a GGP is tidally disrupted by a WD. We studied the dynamics of the debris stream and its subsequent accretion to the WD. We calculated the light curves of the electromagnetic emission that is mainly due to the accretion, and assessed its detection prospect. Several possibilities are proposed for forming a close-in binary system composed of a WD and a GGP. Then, planet-planet scattering, the Kozai-Lidov mechanism, or secular chaos in multi-planet systems may drive the GGP onto a highly eccentric orbit, ultimately leading to its tidal disruption at pericentre. Our findings are:
\begin{itemize}
\item For a Jupiter-like GGP tidally disrupted by a solar-mass WD, the tidal disruption radius is $R_{\rm t}\simeq R_{\odot}$, and the fallback timescale is $t_{\rm fb}\simeq 1.4~\rm days$. The peak energy release rate for a GGP can reach $\sim 10^{41}~\rm erg\ s^{-1}$, which is significantly above the Eddington luminosity.
\item During the circularization phase of the debris stream, we consider that, the stream-broadened collisions may drive a fraction of the material to return to the vicinity of the WD, potentially forming a precursor disk. This may lead to strong interactions between the stream and the precursor disk, thereby enabling the rapid increasing of the disk mass, leading to a super-Eddington accretion phase and the launch of a wind.
\item The emission from the wind originates from its photosphere, which has a radius of $R_{\rm ph,opt}\sim 10^{12-13} \ \rm cm$ and a temperature of $T_{\rm ph,opt}\simeq10^4 \ \rm K$. The emission is therefore mainly in the UV/optical bands, with a peak luminosity reaching $~\sim 10^{37-38}~\rm erg\ s^{-1}$, and the radiation can persist for $\sim 10-100~\rm days$. If the source has a luminosity distance $d_{\rm L}\lesssim 1~\rm Mpc$, the UV/optical band emission would be detectable by instruments such as the ULTRASAT and ZTF.
\item  If the observer's line of sight is aligned with the optically-thin polar region of the wind, X-ray emission may be detectable. The $0.5-4~\rm keV$ peak luminosity can reach $\sim 10^{40}~\rm erg\ s^{-1}$, and the emission can last for a few to tens of days. If the source is also located at $d_{\rm L}\lesssim 1~\rm Mpc$, the X-ray emission would be detectable by instruments such as EP WXT.
\item The event rate of TDEs of free-floating planets by WDs in a typical globular cluster is  $\Gamma_{\rm TDE} \sim 10^{-8}-10^{-7}\ \rm yr^{-1}\ cluster^{-1}$, while the corresponding event rate in the Local Group is $\Gamma_{\rm TDE,LG} \sim 10^{-5}-10^{-4}\ \rm yr^{-1}\ Mpc^{-3}$.
\item If a WD accretes too much mass during the later sub-Eddington accretion phase, it may trigger a nova outburst. We estimate that, for uniformly distributed accreted material, nova may occur for $F_{\rm w}=2/3$ and $h<0.1$, while decreasing $F_{\rm w}$ extends the possible nova regime to larger $h$. If the material is concentrated near the WD equator, nova may occur throughout the explored parameter space.

\end{itemize}

Detection of such a transient event would provide a potential probe of WD-GGP systems formed through short-timescale channels, such as strong scattering, exchange interactions, and capture events, and help draw a comprehensive picture of the dying stage of low-mass stars. 

\section*{Acknowledgements}
We thank the participants of the TDE FORUM (Full-process Orbital to Radiative Unified Modeling) online seminar series for their inspiring discussions. We are grateful to the reviewer for the constructive comments and suggestions that helped improve the manuscript.

\appendix
\section{Critical Mass of the Precursor Disk}
\label{sec:Critical Mass of the Precursor Disk}
In this section, we estimate the critical mass of the precursor disk that could trigger a strong stream-disk interaction (see Section \ref{sec:Stream-disk interaction}). We also estimate the time it takes for the precursor disk to reach that point (see Section \ref{sec: Accretion}).

Following the GGP's disruption, the initially optically thick debris stream expands due to trapped radiation and may reach a cross-sectional radius of $\sim R_{\rm t}$ after several $t_{\rm fb}$ \citep{2021SSRv..217...16B}. Stream-broadened collisions near the apocenter dissipate orbital energy, allowing a fraction of the debris to fall toward the WD and form a precursor disk (see Figure \ref{fig:circulrization and accretion process}a). If the precursor disk remains in the low accretion rate regime, continued stream-broadened collisions would gradually supply the mass to the disk until it reaches a critical mass $M_{\rm si}$ for triggering strong stream-disk interaction. This occurs when the momentum flux of the stream becomes comparable to that of the precursor disk, yielding \citep{2025arXiv251202147L}
\begin{equation}
\label{eq:momentum flux}
    \sqrt{2}\dot{M}_{\rm s} h \sim \frac{M_{\rm si}}{P(R_{\rm c})}
\end{equation}
where $\dot{M}_{\rm s}$ is the mass flux of the debris stream; since at this moment all debris has fallen back, they comprise an ellipsoid of mass $\Delta M$ and of orbital period of $t_{\rm fb}$, thus $\dot{M}_{\rm s}\simeq \Delta M/t_{\rm fb}$. $P(R_{\rm c})$ is the period of circular orbit at $R_{\rm c}$. The disk aspect ratio $h\sim0.01$ accounts for the fact that only a fraction $h$ of the stream flow actually collides with the disk. The factor of $\sqrt{2}$ accounts for the speed ratio between the stream and disk. Adopting $\Delta M= 1/2\,M_{\rm pl}$, Eq. \eqref{eq:momentum flux} gives $M_{\rm si} \sim 10^{-3}\, M_{\rm pl}$.

Before reaching this mass, stream-broadened collisions continuously supply material to the precursor disk, but at a low rate of, e.g., $\dot{M}_{\rm inj}\sim10^{-5} \dot{M}_{\rm s}$. As discussed in Section  \ref{sec:Stream-disk interaction}, we use $t_{\rm c}$ to denote the overall circularization timescale. Therefore, strong stream-disk interaction is expected to be triggered after a delay of $\sim M_{\rm si}/\dot{M}_{\rm inj}\sim 100\,t_{\rm fb}$ after the GGP disruption. Since this delay is much longer than the duration of the subsequent strong stream-disk interactions, the overall circularization timescale is approximately $t_{\rm c}\sim M_{\rm si}/\dot{M}_{\rm inj}\sim 100\,t_{\rm fb}$. 

The above estimate has assumed that the precursor disk remains in the low accretion rate (i.e., the standard thin disk) regime until the onset of strong stream-disk interaction, so that it can accumulates mass without much loss. However, as it grows in mass it may enter the radiation-pressure dominated regime which has higher $h$ and thus a much higher accretion rate (e.g., \citealt{2002apa..book.....F}). In Section \ref{sec:Maximum Mass of the Precursor Disk with Low Accretion Rate}, we showed that this would not happen until it reaches another critical mass of $M_{\rm rad}\simeq 4\times 10^{-3}\, M_{\rm pl}$, which is $\gtrsim M_{\rm si}.$ Therefore, it is safe to assume that the precursor disk remains in the low accretion rate regime before $t_{\rm si}$.

\section{Maximum Mass of the Precursor Disk with Low Accretion Rate}
\label{sec:Maximum Mass of the Precursor Disk with Low Accretion Rate}
 In this section, we estimate the maximum mass of the precursor disk that can be maintained in a low accretion rate regime. We identify the standard thin disk regime as the low accretion rate state, while the slim disk regime represents the high accretion rate state.

 For an accretion disk in a steady state, the thermal balance is described by  $Q^{+} = Q^{-}_{\rm rad}+Q^{-}_{\rm adv}$, where $Q^{+} = 9/4\nu \Sigma \Omega^2$ is the viscous heating rate per unit surface area, $Q^{-}_{\rm rad} = 4acT_{\rm c}^4/(3\kappa \Sigma) $ is the radiative cooling rate, and  $Q^{-}_{\rm adv} = \dot{M}_{\rm acc}c_{\rm s}^2/(2\pi R^2)$ is the advective cooling rate \citep{2002apa..book.....F}. Neglecting wind loss, it becomes
\begin{equation}
\label{Eq:thermal equilibrium}
    \frac{9}{4}\nu \Sigma \Omega^2 \simeq \frac{4acT_{\rm c}^4}{3\kappa \Sigma}+\frac{\dot{M}_{\rm acc}}{2\pi R^2}c_{\rm s}^2,
\end{equation}
where $\dot{M}_{\rm acc}=3\pi\nu\Sigma$ is the local accretion rate. For the local opacity $\kappa$, we consider only electron scattering, which is dominated by Thomson scattering, i.e., $\kappa_{\rm es} =0.2(1+X)\ \rm cm^2\ g^{-1}$. The gas composition we adopt in this paper is the Jupiter's composition, i.e., $\rm X = 0.71$, $\rm Y = 0.24$, and $\rm Z = 0.05$.  The numerical solutions yield an $\dot{M}-\Sigma$ relation, forming the characteristic S-curve (see \citealt{2014ApJ...784...87S}, \citealt{2022hxga.book....3L}, and other studies).

The maximum mass of the precursor disk in the standard thin disk regime is reached when $P_{\rm rad}=P_{\rm gas}=P_{\rm tot}/2$ (see Section \ref{sec: viscous timescale} for the definitions of $P_{\rm rad}$, $P_{\rm gas}$, and $P_{\rm tot}$)  and $Q^{-}_{\rm rad}>>Q^{-}_{\rm adv}$, yielding the threshold accretion rate ($\dot{M}_{\rm rad}\equiv \dot{m}_{\rm rad}\dot{M}_{\rm Edd}$) and surface density at a given radius $R$, above which the radiation pressure dominates:
\begin{equation}
\left\{
\begin{aligned}
   & \dot{m}_{\rm rad}\simeq 10\ \alpha_{\rm -1}^{-1/8} \left( \frac{M}{1\,M_{\rm \odot}}\right)^{-23/16}  \left(\frac{R}{R_{\rm d}}\right)^{21/16} ,\\
 & \Sigma_{\rm rad} \simeq 6\times 10^4\ \alpha_{\rm -1}^{-7/8}\left( \frac{M}{1\,M_{\rm \odot}}\right)^{-1/16} \left(\frac{R}{R_{\rm d}}\right)^{3/16} \ \rm g\ cm^{-2}.
 \end{aligned}
\right.
\end{equation}
where $M$ is the mass of the central object and $R_{\rm d}=2\,R_{\rm t}$ is the disk outer radius. Therefore, the maximum mass of the precursor disk in the standard thin disk regime is $M_{\rm rad}\simeq 2\pi R_{\rm d}^2 \Sigma_{\rm rad}(R_{\rm d})\simeq 4\times 10^{-3} \, M_{\rm pl}$. 

\bibliography{References}{}
\bibliographystyle{aasjournal}
\end{CJK}
\end{document}